\documentclass{article}

\usepackage[strings]{underscore}
\usepackage{arxiv}

\usepackage[numbers]{natbib}
\usepackage{hyperref}
\hypersetup{hidelinks}

\usepackage{graphicx}
\graphicspath{{figures/}}
\usepackage{placeins}
\usepackage{float}
\usepackage{booktabs}
\usepackage{multirow}
\usepackage{subcaption}

\usepackage{amsmath,amssymb,amsfonts}
\usepackage{bm}
\usepackage{siunitx}

\usepackage[T1]{fontenc}
\usepackage{microtype}
\usepackage{enumitem}
\makeatletter
\renewcommand{\normalsize}{%
  \@setfontsize\normalsize{11bp}{12bp}%
  \abovedisplayskip      7\p@ \@plus 2\p@ \@minus 5\p@
  \abovedisplayshortskip \z@ \@plus 3\p@
  \belowdisplayskip      \abovedisplayskip
  \belowdisplayshortskip 4\p@ \@plus 3\p@ \@minus 3\p@
}
\renewcommand{\small}{%
  \@setfontsize\small{10bp}{11bp}%
  \abovedisplayskip      6\p@ \@plus 1.5\p@ \@minus 4\p@
  \abovedisplayshortskip \z@ \@plus 2\p@
  \belowdisplayskip      \abovedisplayskip
  \belowdisplayshortskip 3\p@ \@plus 2\p@ \@minus 2\p@
}
\renewcommand{\footnotesize}{\@setfontsize\footnotesize{9bp}{10bp}}
\renewcommand{\scriptsize}{\@setfontsize\scriptsize{8bp}{9bp}}
\makeatother
\DeclareMathSizes{11bp}{10.95}{8}{6}
\DeclareMathSizes{10bp}{10}{7}{5}
\DeclareMathSizes{9bp}{9}{6}{5}
\DeclareMathSizes{8bp}{8}{6}{5}
\normalsize

\usepackage[most]{tcolorbox}
\tcbset{
  conceptbox/.style={
    colback=gray!8,
    colframe=gray!45,
    colbacktitle=gray!20,
    coltitle=black,
    fonttitle=\bfseries\small,
    fontupper=\small,
    breakable,
    before skip=\medskipamount,
    after skip=\medskipamount,
    left=6pt,
    right=6pt,
    top=4pt,
    bottom=4pt,
  }
}

\AtBeginDocument{%
  \setlength{\headheight}{60pt}%
  \addtolength{\topmargin}{-46pt}%
}

\renewcommand{\headeright}{}

\title{jamica: A JAX-Based Implementation of
  Adaptive Mixture ICA with an
  MNE-Python Interface}

\makeatletter
\renewcommand{\shorttitle}{jamica: Adaptive Mixture ICA in JAX}
\patchcmd{\@maketitle}{\LARGE\sc}{\LARGE\bfseries}{}{%
  \PackageWarning{zenodo}{could not unset small caps on the title}}
\makeatother

\author{
  Sina Esmaeili\,\textsuperscript{1,2}
  \And
  Hamza Abdelhedi\,\textsuperscript{1,2,3}
  \And
  Yorguin Jos\'{e} Mantilla Ramos\,\textsuperscript{2,3}
  \And
  Karim Jerbi\,\textsuperscript{2,3,4}\thanks{Correspondence: \texttt{karim.jerbi@umontreal.ca}}
}

\date{}

\begin{document}
\maketitle

\noindent\textsuperscript{1}\,Institute of Biomedical Engineering, Universit\'{e} de Montr\'{e}al, Montr\'{e}al, QC, Canada.\\
\textsuperscript{2}\,Cognitive and Computational Neuroscience Laboratory (CoCo Lab), Universit\'{e} de Montr\'{e}al.\\
\textsuperscript{3}\,Mila --- Quebec Artificial Intelligence Institute, Montr\'{e}al, QC, Canada.\\
\textsuperscript{4}\,Department of Psychology, Universit\'{e} de Montr\'{e}al.

\bigskip

\begin{abstract}
\noindent
Independent component analysis (ICA) is widely used in electroencephalography (EEG).
Adaptive Mixture ICA (AMICA) learns the probability distribution of each
source and can fit multiple ICA models, but is computationally demanding.
We introduce \texttt{jamica}, an open-source Python implementation of
AMICA for CPUs and GPUs that integrates with MNE-Python.
Single-model fits closely matched
reference Fortran AMICA.
In simulated EEG without noise, \texttt{jamica}, Picard, extended Infomax,
and FastICA all recovered the known scalp maps accurately; with added noise
and artifacts, FastICA recovered them most accurately.
Across three public EEG datasets (96 participants), \texttt{jamica}
achieved higher mean in-sample mutual information reduction than the other
three methods in all nine comparisons (six significant
after correction). The other separation measures did not consistently favor it.
Processing the data in blocks instead of all at once reduced the peak
memory of \texttt{jamica}'s CPU fits by approximately 90\% in our benchmark.
On five mobile EEG recordings, double-precision GPU fits of \texttt{jamica} were
faster than Picard, extended Infomax, and FastICA on four CPU cores, by a median factor of 1.5--4.9 depending on the method. On CPU,
\texttt{jamica} was slower than all three. Mixed precision, which runs the most costly
computations in single precision, shortened GPU fits further, partly
through earlier stopping. However, it changed at least one component substantially
in 17 of 96 recordings. Multi-model fits recovered distinct mixing regimes
in simulations. \texttt{jamica} makes AMICA more accessible for EEG research,
particularly when a GPU is available.
\end{abstract}


\section{Introduction}\label{sec:intro}

Independent component analysis (ICA) is widely used in electroencephalography (EEG) preprocessing and source-level analysis. It represents the sensor recordings as linear mixtures of latent component processes. The component time courses and scalp maps help identify neural activity and non-neural contributions, including ocular, muscular, cardiac, line-noise, and electrode-motion artifacts~\citep{Delorme2004}. ICA algorithms commonly used in magneto- and electroencephalography (M/EEG) analysis include extended Infomax~\citep{BellSejnowski1995,LeeGirolamiSejnowski1999}, FastICA~\citep{Hyvarinen1999_fastica}, and Picard~\citep{Ablin2018}. Although these methods differ in their optimization strategies, their standard
formulations estimate a single unmixing matrix using restricted source-density models. 

Adaptive Mixture Independent Component Analysis (AMICA)~\citep{Palmer2008_icassp,Palmer2011_techreport} extends conventional ICA in two ways. First, it estimates the probability density of each source using an adaptive mixture of generalized-Gaussian distributions, so that it can represent peaked (super-Gaussian), Gaussian-like, flat (sub-Gaussian), skewed, and multimodal sources. Second, it can optionally fit multiple ICA models and estimate the posterior probability of each model given each observation, allowing different
statistical regimes within a recording to be represented
probabilistically. Adaptive density estimation does not require multiple models and is also available in single-model fits.

In a comparison of 22 ICA and blind-source-separation methods across thirteen 71-channel EEG datasets, \citet{Delorme2012} found that AMICA achieved the greatest mutual information reduction and the highest average proportion of near-dipolar component maps. Subsequent work has examined the influence of algorithmic parameters and the number of iterations~\citep{Frank2023} and of the amount of available data~\citep{Frank2025} on decomposition quality. AMICA nevertheless remains computationally demanding, particularly when substantial optimization is required.

Historically, AMICA has been distributed as a Fortran executable \texttt{amica15}/\texttt{amica17}~\citep{Palmer2011_techreport,SCCN_AMICA}, commonly accessed through MATLAB-based environments such as EEGLAB~\citep{Delorme2004} and BeMoBIL~\citep{Klug2022_BeMoBIL}. For Python users, working with the reference implementation requires a separate installation or compilation, file-based
data exchange, and conversion of fitted parameters for integration into existing EEG analysis workflows. Although MNE-Python~\citep{Gramfort2013,Gramfort2014} has long provided access to extended Infomax, FastICA, and Picard through its \texttt{mne.preprocessing.ICA} interface, native support for AMICA was not available at the time of our benchmarks. 

Several Python implementations of AMICA have recently emerged to address these limitations. \citet{ScottHubertyAmicaPython} introduced \texttt{AMICA-Python}, a PyTorch-based~\citep{Paszke2019} implementation featuring a scikit-learn-compatible interface~\citep{Pedregosa2011} and an optional Anderson acceleration, which combines recent iterates to accelerate convergence ~\citep{Anderson1965,WalkerNi2011}. The authors reported close numerical agreement with the Fortran reference across publicly available EEG recordings. Similarly, \citet{Shirazi2026} developed \texttt{pAMICA}, which combines natural-gradient and optional Newton updates, runs on central processing units (CPUs), NVIDIA graphics processing units (GPUs), and Apple GPUs, and is compatible with MNE-Python. Another PyTorch-based implementation, \texttt{pyamica}~\citep{PyAMICA}, supports multi-model fitting, sample-wise model posterior probabilities, and integration with MNE-Python.

Two aspects of AMICA remain underexplored.  First, although AMICA has previously been compared with other ICA and blind-source-separation methods~\citep{Delorme2012}, evaluations of the recent Python implementations have focused primarily on numerical agreement with the Fortran reference. Systematic comparisons with commonly used ICA algorithms across multiple EEG datasets, under matched preprocessing and consistent evaluation criteria, remain limited. Second, the computational performance and memory requirements of Python-based AMICA implementations have not been comprehensively characterized across CPU and GPU architectures, particularly as a function of recording length, data dimensionality and number of iterations. These costs determine whether AMICA is practical for long and high-dimensional EEG recordings.

Here, we present \texttt{jamica}, an open-source implementation of AMICA distributed under the BSD-3-Clause license and based on the adaptive source-density model and asymptotic Newton optimization framework described by \citet{Palmer2008_icassp,Palmer2011_techreport}. The package provides NumPy and JAX backends with just-in-time compilation and hardware acceleration on CPUs and GPUs~\citep{JAX2018}. Block-wise computation reduces peak memory requirements for long EEG recordings, and an optional mixed-precision mode speeds up the most costly step of each iteration while keeping the parameter estimates in double precision. The implementation supports both single- and multi-model AMICA, accepts NumPy arrays and MNE-Python objects, and integrates with the standard ICA workflows of MNE-Python. Single-model \texttt{jamica} has since been integrated into MNE-Python~1.13 as a method of the standard ICA interface~\citep{MNE_PR14247}. It thus differs from the three PyTorch packages above in being built on JAX and in being part of MNE-Python itself.
 
The evaluation of \texttt{jamica} focuses on four aspects (Figure~\ref{fig:experiment-map}). We first assess its numerical agreement with the reference Fortran AMICA implementation and its integration with MNE-Python (\textbf{Q1}).
We then compare the source-separation performance of single-model AMICA with that of Picard, extended Infomax, and FastICA using simulated EEG with known sources and recordings from 96 participants across three public EEG datasets (\textbf{Q2}). 
We examine computational performance on CPUs and GPUs, with particular attention to the effects of block size, numerical precision, and number of iterations on runtime and memory requirements (\textbf{Q3}).
Finally, we investigate the ability of multi-model AMICA to recover known changes in mixing structure and explore its application to empirical EEG (\textbf{Q4}).
Section~\ref{sec:implementation} describes the AMICA model and its implementation, while Sections~\ref{sec:protocol} and~\ref{sec:results} present the experimental protocols and corresponding results.

\begin{figure}[tbp]
\centering
\definecolor{jmQone}{HTML}{3B6EA8}\definecolor{jmQtwo}{HTML}{2E8A5C}%
\definecolor{jmQthree}{HTML}{B8742A}\definecolor{jmQfour}{HTML}{8A4FA3}%
\newcommand{\jmhead}[3]{\begin{tcolorbox}[colback=#1,colframe=#1,coltext=white,arc=2pt,boxrule=0pt,left=2pt,right=2pt,top=2pt,bottom=2pt,boxsep=0pt,before skip=0pt,after skip=0pt,height=1.05cm,fontupper=\scriptsize\raggedright]\textbf{#2}\\#3\end{tcolorbox}}%
\newcommand{\jmexp}[4]{\begin{tcolorbox}[colback=#1!7,colframe=#1,coltext=black,arc=2pt,boxrule=0.5pt,left=2pt,right=2pt,top=1pt,bottom=1pt,boxsep=0pt,nobeforeafter,box align=top,fontupper=\scriptsize\raggedright]\textbf{#2}\\{\color{black!65}#3\ \textperiodcentered\ #4}\end{tcolorbox}\par\vspace{2pt}}%
\newcommand{\jmdata}[2]{\scriptsize\raggedright\textbf{#1}\newline{\color{black!65}#2}}%
\scriptsize
\setlength{\tabcolsep}{2pt}
\renewcommand{\arraystretch}{1.0}
\begin{tabular}{@{}p{0.155\linewidth}p{0.19\linewidth}p{0.19\linewidth}p{0.235\linewidth}p{0.19\linewidth}@{}}
 & \jmhead{jmQone}{Q1 Agreement}{with Fortran AMICA and MNE-Python}
 & \jmhead{jmQtwo}{Q2 Source separation}{single model, against other ICA methods}
 & \jmhead{jmQthree}{Q3 Runtime and memory}{block size, precision, iterations}
 & \jmhead{jmQfour}{Q4 Multi-model AMICA}{recovery of mixing regimes} \\[2pt]
\multicolumn{5}{@{}l}{\textit{Simulated and test data}}\\
\midrule
\jmdata{Six-source simulation}{known mixing}
 & \jmexp{jmQone}{vs Fortran AMICA 1.7}{3 configurations}{\textbf{Fig.~\ref{fig:reference-agreement}A--B}} & & & \\[3pt]
\jmdata{Simulated EEG}{32 sources, 59 channels, 20 simulations}
 & & \jmexp{jmQtwo}{Scalp-map recovery}{clean data}{\textbf{Fig.~\ref{fig:reference-agreement}C--E}} & & \\[3pt]
\jmdata{Three-regime simulation}{16 sources, 10 simulations}
 & & & & \jmexp{jmQfour}{Regime recovery, 1 to 10 models}{10 simulations + controls}{\textbf{Fig.~\ref{fig:multimodel}A--C}} \\[2pt]

\multicolumn{5}{@{}l}{\textit{Real EEG (OpenNeuro; Table~\ref{tab:datasets-configs})}}\\
\midrule
\jmdata{Table tennis}{mobile, 120 channels, $n=25$}
 & \jmexp{jmQone}{vs Fortran AMICA 1.7}{$n=1$}{\textbf{Fig.~\ref{fig:reference-agreement}A}}
 & \jmexp{jmQtwo}{MIR, PMI, dipolarity}{$n=25$}{\textbf{Fig.~\ref{fig:real-eeg-benchmark}; Table~\ref{tab:replication}}}
 & \jmexp{jmQthree}{Fit time}{$n=5$}{\textbf{Fig.~\ref{fig:iterations}A}}
   \jmexp{jmQthree}{Block size, iterations}{$n=25$}{\textbf{Figs.~\ref{fig:chunk-time-memory}, \ref{fig:iterations}B--E}}
 & \jmexp{jmQfour}{1 to 10 models, 120 or 19 channels}{$n=25$ per channel set}{\textbf{Fig.~\ref{fig:multimodel}D--E}}
   \jmexp{jmQfour}{Phase-randomized surrogates}{$n=5$}{\textbf{Fig.~\ref{fig:multimodel}D--E}} \\
\jmdata{Eyes-closed rest}{19 channels, $n=29$}
 & & \jmexp{jmQtwo}{MIR, PMI, dipolarity}{$n=29$}{\textbf{Fig.~\ref{fig:real-eeg-benchmark}; Table~\ref{tab:replication}}}
 &
 & \jmexp{jmQfour}{1 to 10 models}{$n=29$}{\textbf{Fig.~\ref{fig:multimodel}D--E}}
   \jmexp{jmQfour}{Phase-randomized surrogates}{$n=5$}{\textbf{Fig.~\ref{fig:multimodel}D--E}} \\
\jmdata{Eyes-open rest}{123 channels, $n=42$}
 & & \jmexp{jmQtwo}{MIR, PMI, dipolarity}{$n=42$}{\textbf{Fig.~\ref{fig:real-eeg-benchmark}; Table~\ref{tab:replication}}}
 &
 & \jmexp{jmQfour}{1 to 10 models}{$n=42$}{\textbf{Fig.~\ref{fig:multimodel}D--E}} \\
\bottomrule
\end{tabular}
\caption{\textbf{Experimental design.}
Columns show the four research questions (Q1--Q4), and rows show the
datasets. Each box names an experiment, its sample size, and the figure or
table that reports it.
Only experiments reported in a main-text figure or table are shown;
Supplementary Figure~\ref{fig:experiment-map-full} shows all of them.
$n$: number of recordings; MIR: mutual information reduction; PMI: pairwise mutual information.}
\label{fig:experiment-map}
\end{figure}

\section{AMICA model and software implementation}\label{sec:implementation}

\begin{figure}[tbp]
    \centering
    \includegraphics[width=\linewidth]{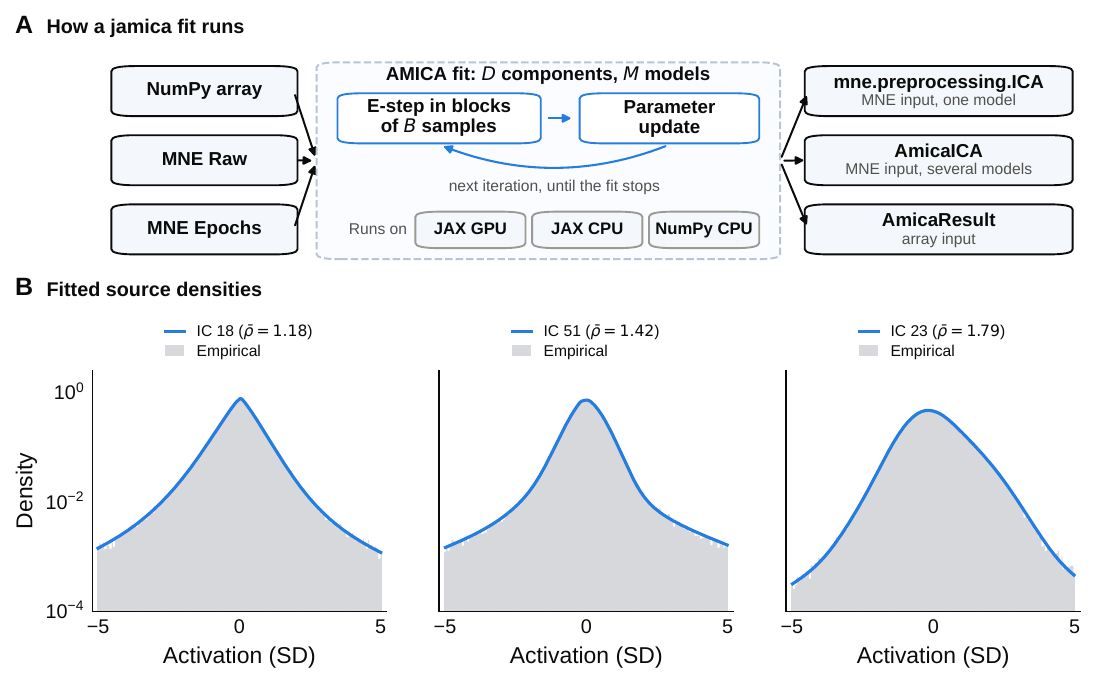}
    \caption{\textbf{AMICA workflow and adaptive source densities.}
\textbf{(A)} Data enter as NumPy arrays or MNE-Python objects. Each iteration
runs the expectation step (E-step) in blocks of $B$ samples and then updates
the parameters, on one of three backends. A single-model fit of MNE-Python data
returns an \texttt{mne.preprocessing.ICA} object, a multi-model fit an
\texttt{AmicaICA} object, and a fit of an array an \texttt{AmicaResult}.
$D$ is the number of retained components, $M$ the number of models, and $B$ the block size.
\textbf{(B)} Empirical (gray) and fitted (blue) activation densities for three
components from Table tennis sub-01. SD: standard deviation;
$\bar{\rho}$: mixture-weighted mean shape parameter.}
    \label{fig:amica-workflow}
\end{figure}

AMICA extends ICA in two ways. It estimates each source's probability density as a mixture of \(K\) generalized-Gaussian distributions, allowing it to represent more varied shapes than conventional ICA. It can also fit \(M\) ICA models to the same recording, with a probability assigned to each model at every sample. Thus, \(K\) controls the flexibility of the source densities, while \(M\) determines the number of decompositions. Most experiments in this study use a single model (\(M=1\)), as in standard ICA preprocessing. Figure~\ref{fig:amica-workflow} illustrates the implementation in \texttt{jamica}; the mathematical derivations of AMICA are given by \citet{Palmer2008_icassp,Palmer2011_techreport}.

\subsection{AMICA model and estimation}
\label{sec:amica-model}

Let \(\mathbf{x}_t\in\mathbb{R}^{D}\) be the observation at time \(t\) after centering and whitening the data in a space of \(D\) principal components. Whitening makes these components uncorrelated with unit variance. For model \(m\), AMICA estimates an invertible unmixing matrix \(\mathbf{W}^{(m)}\in\mathbb{R}^{D\times D}\) and a center \(\mathbf{c}^{(m)}\in\mathbb{R}^{D}\). The estimated source activations are

\begin{equation}
\mathbf{s}^{(m)}_t =
\mathbf{W}^{(m)}
\left(\mathbf{x}_t-\mathbf{c}^{(m)}\right).
\label{eq:amica-unmixing}
\end{equation}

Each source \(i\) has a probability density \(p_i^{(m)}\), represented by a mixture of \(K\) generalized-Gaussian densities:

\begin{equation}
p_i^{(m)}(s)
=
\sum_{k=1}^{K}
\alpha_{ik}^{(m)}
q\left(
s;\mu_{ik}^{(m)},\beta_{ik}^{(m)},\rho_{ik}^{(m)}
\right).
\label{eq:amica-source-density}
\end{equation}

Here, \(q\) is the generalized-Gaussian density, with location \(\mu\), inverse scale \(\beta\), and shape \(\rho\): \(q(s;\mu,\beta,\rho)=\frac{\beta}{2\,\Gamma(1+1/\rho)}\exp\left(-\left|\beta(s-\mu)\right|^{\rho}\right)\). The mixture weights \(\alpha_{ik}^{(m)}\) are nonnegative and sum to one for each source. For example, \(\rho=1\) gives a Laplacian density and \(\rho=2\) a Gaussian density. Mixing these densities allows AMICA to represent asymmetric and multimodal source distributions (Figure~\ref{fig:amica-workflow}B).

Assuming independence of the sources within each model, the density of an observation is

\begin{equation}
p(\mathbf{x}_t)
=
\sum_{m=1}^{M}
\pi_m
\left|\det \mathbf{W}^{(m)}\right|
\prod_{i=1}^{D}
p_i^{(m)}
\left(s_{it}^{(m)}\right),
\qquad
\pi_m\geq0,\quad
\sum_{m=1}^{M}\pi_m=1,
\label{eq:amica-marginal}
\end{equation}

where \(\pi_m\) is the prior probability of model \(m\) and \(s_{it}^{(m)}\) is the activation of source \(i\) at time \(t\). The conditional density \(p(\mathbf{x}_t\mid m)\) is the determinant-weighted product of the source densities in the sum above. For \(M>1\), Bayes' rule gives the posterior probability of each model:

\begin{equation}
p(m\mid\mathbf{x}_t)
=
\frac{\pi_m p(\mathbf{x}_t\mid m)}
{\sum_{m'=1}^{M}\pi_{m'} p(\mathbf{x}_t\mid m')}.
\label{eq:amica-posterior}
\end{equation}

These probabilities describe how well each model explains an observation, given its prior weight. They have been used to study changes in brain dynamics~\citep{Hsu2018}, although AMICA does not explicitly model temporal dependencies or transitions.

The parameters \(\Theta\) are estimated by maximizing the log-likelihood over all \(T\) observations:

\begin{equation}
\mathcal{L}(\Theta)
=
\sum_{t=1}^{T}
\log p(\mathbf{x}_t;\Theta).
\label{eq:amica-likelihood}
\end{equation}

Estimation follows the expectation--maximization (EM) framework of AMICA. Posterior responsibilities and likelihoods are evaluated in log space for numerical stability. The mixing matrices are initially updated using the natural gradient~\citep{Amari1996}. After 50 iterations by default, the optional pairwise asymptotic Newton update uses approximate curvature information to accelerate convergence, as described by \citet{Palmer2008_icassp}. The unmixing matrices are obtained by inversion.

The implementation differs from the original algorithmic description in two respects. To resolve the scale ambiguity of ICA, \texttt{jamica} normalizes the columns of the mixing matrix \(\mathbf{A}^{(m)}=(\mathbf{W}^{(m)})^{-1}\) rather than the rows of the unmixing matrix, rescaling the source-density parameters to preserve the likelihood. If a component or component pair fails the positive-definiteness conditions for the Newton update, the entire matrix update for that model uses the natural gradient instead. Further details on normalization, numerical safeguards, and stopping criteria are given in the Supplementary Methods.

\subsection{Python, JAX, and MNE-Python implementation}

\texttt{jamica} provides NumPy~\citep{Harris2020} and JAX~\citep{JAX2018} backends for single- and multi-model AMICA. JAX compiles numerical operations for CPUs and compatible GPUs, whereas NumPy provides a CPU alternative. Both use the same statistical model and estimator interface: \texttt{AmicaConfig} specifies the fitting parameters, and \texttt{AmicaResult} contains the fitted model and optimization diagnostics.

\paragraph{Block-wise computation.}
Evaluating the expectation step (E-step) for a long recording can require substantial memory. Instead of processing all \(T\) samples at once, \texttt{jamica} processes blocks of \(B\) samples and accumulates sufficient statistics before updating the parameters. This preserves full-batch estimation, although differences in floating-point arithmetic may accumulate during optimization. The largest sample-dependent temporary arrays thus scale as \(\mathcal{O}(BMDK)\) instead of \(\mathcal{O}(TMDK)\).

\paragraph{Mixed precision.}
The optional mixed-precision mode (\texttt{dtype="mixed"}) evaluates costly sample-level E-step operations in 32-bit floating point (float32). Model parameters, accumulated statistics, likelihood calculations, and parameter updates remain in 64-bit floating point (float64). On supported GPUs, a specialized kernel accelerates eligible E-step operations (Supplementary Methods).

\paragraph{MNE-Python integration.}
The \texttt{fit\_ica} interface accepts MNE-Python \texttt{Raw} and \texttt{Epochs} objects and follows its pre-whitening and principal component analysis (PCA) conventions~\citep{Gramfort2013,Gramfort2014}. Single-model fits return an \texttt{mne.preprocessing.ICA} object for component inspection, exclusion, and reconstruction, with the complete AMICA result stored in \texttt{amica\_result\_}. For multi-model fits, \texttt{AmicaICA} holds an ICA object for each model and the sample-wise posterior model probabilities. Reconstruction requires selecting a model.

\subsection{Installation and use}
\label{sec:installation}

Install \texttt{jamica} from PyPI using \texttt{pip install jamica}. The core package requires NumPy and SciPy~\citep{Harris2020,Virtanen2020}; optional dependencies support JAX, CUDA~12 GPU acceleration, MNE-Python, ICLabel classification~\citep{Li2022}, and visualization.

MNE-Python~1.13 and later support single-model AMICA directly through \texttt{ICA(method="jamica")}. The following example fits ICA on a high-pass-filtered copy and applies the decomposition to the original recording. It assumes sufficient data rank for 64 components and that components 0 and 3 have been identified as artifacts. MNE-Python's default iteration limit for AMICA is 500; we used 3,000 in the main single-model EEG benchmark.

\begin{verbatim}
import mne

raw = mne.io.read_raw_fif("sub-01_eeg.fif", preload=True)
raw_fit = raw.copy().filter(l_freq=1.0, h_freq=None)

ica = mne.preprocessing.ICA(
    n_components=64, method="jamica",
    max_iter=3000, rng=42,
)
ica.fit(raw_fit)
ica.plot_components()

ica.exclude = [0, 3]  # Identified artifact components
raw_clean = ica.apply(raw.copy())
\end{verbatim}

Solver options can be passed through \texttt{fit\_params}. With earlier supported MNE-Python versions, call \texttt{jamica.fit\_ica} instead. For array-based analyses with one or several models, the standalone \texttt{Amica} estimator and \texttt{AmicaConfig} provide access to the fitted parameters and model probabilities. Multi-model fits on MNE-Python objects use \texttt{AmicaICA}. The \texttt{chunk\_size} option selects a block size automatically by default, accepts an explicit size, or disables blocking when set to \texttt{None}. Documentation and examples, including diagnostic and visualization tools, are available on the project website.

\subsection{Practical guidance}
\label{sec:practical-guidance}

For researchers using AMICA within MNE-Python, we
recommend starting with the standard ICA interface
and automatic block-size selection.
GPU execution is preferable for long recordings when
available, whereas conventional ICA methods remain
practical alternatives on CPU.
The iteration limit should be guided by likelihood
progression and the quality of the resulting components.
Mixed precision is useful for reducing the cost of
long fits, but we recommend checking agreement with
float64 when interpreting individual components.
Multi-model analyses should remain exploratory unless
supported by independent validation.

\section{Validation and benchmark protocol}
\label{sec:protocol}

Figure~\ref{fig:experiment-map} summarizes the experiments for each research question. Random seeds, software versions, and experimental settings were recorded in per-fit manifests. The benchmark repository contains scripts for preprocessing, fitting, metric estimation, statistical analysis, and figure and table generation (Supplementary Methods; Software and Data Availability).

\subsection{Datasets}
\label{sec:data}

We used three simulations with known ground truth: six mixed sources to test agreement with Fortran AMICA (Q1), 32 cortical sources projected onto 59 EEG channels to assess source recovery (Q2), and 16 sources with three mixing regimes to assess multi-model recovery (Q4). We also used the MNE-Python sample recording to compare full-batch and block-wise fitting (Q1).

The real-EEG benchmarks used three OpenNeuro datasets (96 participants; Table~\ref{tab:datasets-configs}). \emph{Table tennis} (ds004505, v1.0.4; $n=25$) contains mobile EEG recorded during table tennis~\citep{Studnicki2022,Studnicki2023,OpenNeuro_ds004505}. \emph{Eyes-closed rest} (ds004504, v1.0.6; $n=29$) contains low-density EEG from healthy controls~\citep{Miltiadous2023,OpenNeuro_ds004504}. \emph{Eyes-open rest} (ds004621, v1.0.4; $n=42$) contains high-density EEG recorded during visual fixation~\citep{Dzianok2022,OpenNeuro_ds004621}. We used the raw Brain Imaging Data Structure (BIDS) recordings rather than preprocessed derivatives~\citep{Gorgolewski2016_BIDS,Pernet2019_EEGBIDS}.

After selecting scalp channels, we resampled the recordings to 250~Hz, band-pass filtered them at 1--100~Hz~\citep{Klug2021}, and notch filtered at 60~Hz for Table tennis or 50~Hz for the resting-state datasets. Within each comparison, all estimators received the same continuous data and the same number of retained PCA components (Table~\ref{tab:datasets-configs}). We retained the original reference and applied no dual-layer cleaning, prior ICA-based artifact removal, likelihood-based sample rejection, or task-specific epoch selection.

\begin{table}[htbp]
\centering
\caption{\textbf{EEG datasets and retained dimensionality.}
Recording durations are medians [IQR]; sample-to-dimension
ratios are medians (range).}
\label{tab:datasets-configs}

\small
\setlength{\tabcolsep}{2pt}
\renewcommand{\arraystretch}{1.08}

\begin{tabular}{
    >{\raggedright\arraybackslash}p{2.3cm}
    >{\raggedright\arraybackslash}p{1.8cm}
    c
    >{\raggedright\arraybackslash}p{2.95cm}
    >{\raggedright\arraybackslash}p{2.8cm}
    >{\raggedright\arraybackslash}p{2.45cm}
    >{\raggedright\arraybackslash}p{2.45cm}
}
\toprule
Dataset &
OpenNeuro ID &
$n$ &
Channels $\rightarrow$ PCs &
Sampling rate; duration &
$T/C^2$ &
 $T/D^2$ \\
\midrule

\textbf{Table tennis} &
ds004505 &
25 &
120 selected $\rightarrow$ 64 PCs
(270--340 stored) &
250~Hz native;
74.5 [70.5, 76.4] min &
77.6 (54.5--94.8) &
272.8 (191.7--333.2) \\

\textbf{Eyes-closed rest} &
ds004504 &
29 &
19 $\rightarrow$ 15 PCs &
500 $\rightarrow$ 250~Hz;
13.8 [13.2, 14.7] min &
572.5 (520.4--704.4) &
918.6 (835.0--1130.1) \\

\textbf{Eyes-open rest} &
ds004621 &
42 &
123 of 127 stored $\rightarrow$ 64 PCs
(128-channel system) &
1000 $\rightarrow$ 250~Hz;
12.1 [11.9, 12.5] min &
12.0 (10.9--15.7) &
44.4 (40.3--58.0) \\

\bottomrule
\end{tabular}

\vspace{3pt}
\begin{minipage}{\linewidth}
\footnotesize
\textit{Notes.}
$T$ is the number of samples, $C$ the number of analyzed scalp channels,
and $D$ the retained PCA dimensionality~\citep{Delorme2012,Frank2025}.
All recordings were analyzed at 250~Hz.
\end{minipage}
\end{table}

\subsection{Q1: Agreement with Fortran AMICA and MNE-Python interoperability}
\label{sec:reference-mne-interoperability}

We compared \texttt{jamica} with Fortran AMICA~1.7~\citep{Palmer2011_techreport,SCCN_AMICA} on simulated data obtained by mixing six independent sources of different distributions with a known mixing matrix. Fixed initialization starts both implementations from the same deterministic values; free initialization lets each draw its own random starting values. With fixed initialization, we tested three single-model configurations: $K=1$ and $K=3$ with Newton updates, and $K=3$ with natural-gradient updates only. We repeated the $K=3$ Newton comparison with free initialization across five seeds. We measured relative differences in final log-likelihood and absolute correlations between unmixing rows matched by the Hungarian algorithm~\citep{Kuhn1955,Crouse2016}. Matching and the absolute value account for the permutation and sign ambiguities of ICA. We summarize each comparison by the lowest matched-row correlation, \(r_W^{\min}\), and call \(1-r_W^{\min}\) the worst-row mismatch.

We also compared the implementations on Table tennis sub-01 (30,000 samples, 64 retained components, 100 iterations). The reference build and its source modifications are described in the Supplementary Methods. We then tested agreement across JAX-GPU, JAX-CPU, and NumPy-CPU~\citep{JAX2018,Harris2020} on the 25 Table tennis recordings, with the same inputs, seeds, settings, and iteration limit for all three. For each pair of the three, we computed the lowest matched-row correlation and the difference in mutual information reduction (Section~\ref{sec:single-model-real-eeg}). Finally, we tested agreement between full-batch and block-wise fitting on the MNE-Python sample recording (30 retained components, 100 iterations, blocks of 1,024 samples), using the difference in final log-likelihood and the relative Frobenius difference between the unmixing matrices. 

To test MNE-Python interoperability, we fitted \texttt{Raw} and \texttt{Epochs} objects and tested source extraction, component exclusion, and reconstruction. Additional tests covered transform--inverse-transform reconstruction, rank-deficient inputs with explicit component counts not exceeding the data rank, channel reordering, same-seed reproducibility, and ICLabel compatibility~\citep{Gramfort2013,Gramfort2014,PionTonachini2019,Li2022}.

\subsection{Q2: Single-model source separation}
\label{sec:single-model-benchmark}

\subsubsection{Simulated EEG with known sources}
\label{sec:single-model-synthetic}

We projected 32 cortical sources onto 59 EEG channels using a fixed-orientation forward model from the MNE-Python sample dataset~\citep{Gramfort2013,Gramfort2014}. Each simulation contained 1,200~s of data at 250~Hz. Across 20 simulations, we varied source locations and waveforms, using spectrally colored carriers and marginal matching to preserve non-Gaussian source distributions (Supplementary Methods). Recordings were average-referenced and high-pass filtered at 1~Hz.

\emph{Matched-input benchmark (clean data).} All estimators received identical centered, PCA-whitened data (32 retained components) and the same orthogonal initial unmixing matrix (QR decomposition, seed~42). We compared single-model \texttt{jamica} ($K=3$, JAX-GPU, float64), at iteration limits of 3,000 and 10,000, with non-orthogonal extended Picard, extended Infomax, and FastICA. The comparators used their own stopping criteria and a 5,000-iteration limit.

We mapped estimated mixing matrices back to sensor space, centered true and estimated maps across channels, matched them by maximizing absolute Pearson correlations with Hungarian assignment, and aligned their signs. For each simulation, we calculated the median absolute correlation across the 32 matched sources. We define the map error as one minus this median.

\emph{MNE-interface benchmark.} A second benchmark used the estimators' MNE-Python interfaces, with 20 simulations per condition: clean EEG, sensor noise alone, and noise with electrooculographic (EOG) artifacts, electrocardiographic (ECG) artifacts, or both. We retained 32 components in the clean and noise-only conditions and 36 in the remaining conditions. We assessed map recovery, source time-course correlations using the same map assignment, and the Amari index~\citep{Amari1996}. In both benchmarks, we summarized each metric by its median and interquartile range across simulations.

\subsubsection{Real-EEG benchmark}
\label{sec:single-model-real-eeg}

For each participant, we fitted \texttt{jamica} through \texttt{jamica.fit\_ica} (JAX-GPU, $M=1$, $K=3$, learning rate 0.01, float64, iteration limit 3,000, seed~42). Picard~\citep{Ablin2018}, extended Infomax~\citep{BellSejnowski1995,LeeGirolamiSejnowski1999}, and FastICA~\citep{Hyvarinen1999_fastica} were fitted through MNE-Python~\citep{Gramfort2013,Gramfort2014} with the same dimensionality and seed. Picard used non-orthogonal extended mode (\texttt{ortho=False}, \texttt{extended=True}) and FastICA used the log-cosh contrast (\texttt{fun='logcosh'}), both with tolerance $10^{-6}$. Extended Infomax used a weight-change tolerance of $10^{-7}$. Each comparator used its own stopping criterion with a limit of 5,000 iterations.

\emph{Stopping rules.} By default, a \texttt{jamica} fit stops before its iteration limit in three cases (Supplementary Methods). First, the likelihood increment stays below $10^{-9}$ for more than 10 consecutive iterations. Second, the matrix-update norm falls to $10^{-7}$ or below. Third, the likelihood decreases while the learning rate is at or below its minimum of $10^{-8}$. We refer to the third case as the learning-rate floor.

Because the true sources are unknown, we evaluated statistical separation and spatial plausibility using three measures~\citep{Delorme2012,Frank2022}. Our primary measure, mutual information reduction (MIR), quantifies the decrease in statistical dependence after ICA~\citep{Delorme2012,Frank2022,Frank2025}:

\begin{equation}
\mathrm{MIR}
=
\sum_i h(X_i)
-
\sum_i h(Y_i)
+
\log_2 \left| \det \mathbf{W} \right|,
\end{equation}

where $X_i$ are the retained PCA-space inputs, $Y_i$ the estimated sources, $h$ the marginal differential entropy in bits, and $\mathbf{W}\in\mathbb{R}^{D\times D}$ the unmixing matrix. We estimated MIR in-sample on identical subsamples of up to 20,000 observations per participant and converted bits/sample to kbits/s.

Remnant pairwise mutual information (remnant PMI) measures the dependence remaining between pairs of sources relative to that between the original scalp channels~\citep{Frank2022}:

\begin{equation}
\mathrm{PMI}_{\mathrm{rem}}
=
100
\frac{\operatorname{mean}_{i<j} I(Y_i;Y_j)}
{\operatorname{mean}_{i<j} I(U_i;U_j)},
\label{eq:remnant-pmi}
\end{equation}

where $I$ is mutual information and $U_i$ denotes the input scalp-channel signals (all analyzed channels). We used 32 quantile bins per signal, without clipping, and Miller--Madow bias correction.

We assessed dipolarity by fitting a single equivalent current dipole to each component map in MNE-Python using the four-shell spherical head model of \citet{Frank2022}. We report the percentage of maps with residual variance of at most 5\% and 10\%~\citep{Delorme2012,Frank2022}. Full estimator and metric settings are given in the Supplementary Methods.

\subsubsection{Statistical analysis}
\label{sec:stats-analysis}

Hypothesis tests were restricted to the real-EEG single-model benchmark. All other experiments were summarized descriptively, with the simulation, not the individual component, as the unit of replication.

Within each dataset, we calculated paired participant-level differences (\texttt{jamica} minus comparator). For MIR, we report mean differences, Cohen's $d_z$ (the mean difference divided by its sample standard deviation), and pointwise 95\% percentile bootstrap confidence intervals (10,000 paired participant-level resamples, seed~42). Two-sided paired $t$-test $p$-values were Holm-adjusted across the nine primary contrasts~\citep{Holm1979}. Two-sided Wilcoxon signed-rank tests served as sensitivity analyses~\citep{Wilcoxon1945}. We also counted participants with positive MIR differences.

Remnant PMI and dipolarity at each residual-variance threshold were secondary, exploratory outcomes. We report paired effect estimates, bootstrap confidence intervals, and unadjusted and Holm-adjusted $p$-values, correcting separately within each metric family (Supplementary Table~\ref{tab:secondary-outcomes}).

\subsection{Q3: Runtime and memory use}
\label{sec:runtime-memory-convergence}

We first examined the memory savings from blocking and the effect of block size on runtime. We then compared fit times and varied the number of iterations, including comparisons with other AMICA implementations. Finally, we examined mixed precision and likelihood progression. Table~\ref{tab:q3-experiments} summarizes the seven experiments and their computational settings; the paragraphs below follow its rows. In the experiments that fix the number of iterations, we disabled early stopping so that each fit would run for that number.

\begin{table}[tbp]
\centering
\caption{\textbf{Computational benchmark configurations.}
All recordings are from the Table tennis dataset
unless otherwise indicated.}
\label{tab:q3-experiments}
\small
\setlength{\tabcolsep}{3pt}
\begin{tabular}{@{}>{\raggedright\arraybackslash}p{2.4cm}
>{\raggedright\arraybackslash}p{2.7cm}
>{\raggedright\arraybackslash}p{3.5cm}
>{\raggedright\arraybackslash}p{2.6cm}
>{\raggedright\arraybackslash}p{1.5cm}
>{\raggedright\arraybackslash}p{2.5cm}@{}}
\toprule
Analysis & Recordings & Hardware per fit & Iterations
& \shortstack[l]{Early\\stopping} & Results \\
\midrule
Memory saved by blocks
& 6
& JAX-CPU, eight threads
& 60
& Disabled
& Suppl.\ Fig.~\ref{fig:memory-scaling};
Tab.~\ref{tab:memory-pair-agreement} \\

Block size
& 25 (20 at the largest block)
& one H100 or 64 CPU threads
& 3,000 (GPU), 250 (CPU)
& Disabled
& Fig.~\ref{fig:chunk-time-memory} \\

Fit time
& 5
& one H100 or four CPU cores
& up to 3,000 (\texttt{jamica}), 5,000 (others)
& Enabled
& Fig.~\ref{fig:iterations}A \\

Number of iterations
& 25
& one H100 or 64 CPU threads
& 100--3,000 (GPU), 50--500 (CPU)
& Disabled
& Fig.~\ref{fig:iterations}B--E \\

Other AMICA implementations
& one per dataset, three seeds
& one H100 or eight CPU cores
& 100--1,000
& Disabled
& Suppl.\ Tabs.~\ref{tab:cross-implementation},
\ref{tab:runtime-slopes} \\

Mixed precision
& all 96 participants
& one H100
& up to 3,000
& Enabled
& Suppl.\ Tabs.~\ref{tab:mixed-precision},
\ref{tab:mixed-stopping} \\

Convergence
& 25 (likelihood traces); 96 (stopping)
& one H100; CPU comparators
& up to 3,000 (\texttt{jamica}), 5,000 (others)
& Enabled
& Suppl.\ Tab.~\ref{tab:stopping-status};
Fig.~\ref{fig:convergence-supplement} \\
\bottomrule
\end{tabular}
\end{table}

\emph{Memory saved by blocks.} We compared full-batch and block-wise float64 JAX-CPU fits on six Table tennis recordings (sub-01--sub-06, 64 components, seed~0). Automatic blocking selected 4,096 samples. We measured peak memory. To check that the two fits of a pair agreed, we compared their final likelihoods (absolute difference) and their unmixing matrices. For the matrices, we matched rows, aligned signs, and computed the lowest matched-row correlation and the relative Frobenius difference (without further row rescaling).

\emph{Block size.} In a separate sweep of 25 recordings (64 retained components), we varied block size from 1,024 to 1,048,576 samples and included full-batch fits. The sweep covered \texttt{jamica} in float64 and mixed precision, AMICA-Python, \texttt{pAMICA}, and \texttt{pyamica}, each on GPU and on CPU. The largest block size could be used only on the 20 recordings longer than 1,048,576 samples. We report medians of total fit time, time per iteration per million samples, and peak memory. The CPU sweeps used EPYC~9655 processors. Fortran AMICA ran single-threaded in the CPU sweeps and is therefore not shown with the 64-thread fits. We compared it at eight threads in the experiment on other AMICA implementations.

\emph{Fit time.} We timed every estimator on five Table tennis recordings (sub-01, sub-02, sub-04, sub-09, sub-19). Each ran until its own stopping criterion or iteration limit was reached. We timed the estimator call only, and warm-up runs were not timed. CPU times came from separate fits on dedicated cores, not from the CPU fits of the real-EEG benchmark (Section~\ref{sec:single-model-real-eeg}), which were packed densely on shared nodes (Supplementary Methods).

\emph{Number of iterations.} To measure the effect of the number of iterations, we varied it on the 25 Table tennis recordings at a block size of 65,536 samples, for the same implementations as in the block-size sweep.

\emph{Other AMICA implementations.} We compared \texttt{jamica}, AMICA-Python, \texttt{pAMICA}, \texttt{pyamica}, and Fortran AMICA~1.7 on PCA-projected data from one recording per dataset ($M=1$, $K=3$, learning rate 0.1, Newton updates where supported). Using three seeds at each of 100, 400, 700, and 1,000 iterations, we estimated per-iteration cost and fixed overhead from least-squares slopes and intercepts of fit time against completed iterations. Initialization and algorithm constants remained implementation-specific where required. We measured the numerical agreement of each implementation with the float64 full-batch JAX-CPU fit of \texttt{jamica}.

\emph{Mixed precision.} We compared mixed precision with float64 across all 96 EEG recordings on GPU and in the block-size and iteration experiments. Both precisions used the same version of \texttt{jamica}. We evaluated paired differences in MIR, remnant PMI, dipolarity, fit time, and stopping behavior. We also computed the absolute correlation between each mixed-precision component and its matched float64 component (unmixing rows expressed in sensor space and matched by the Hungarian algorithm).

\emph{Convergence.} For the float64 GPU fits of the 25 Table tennis recordings, we recorded the likelihood at each iteration and identified when 95\% and 99\% of its total observed gain had been reached. We compared stopping reasons across estimators for all 96 participants.

Peak host memory was measured as process resident set size (RSS). In the GPU sweeps and fixed-iteration comparisons, we sampled whole-device memory using NVIDIA Management Library (NVML) every 50~ms, recording framework allocator counters separately. The Supplementary Methods describe timing normalization, repeated CPU fits, and hardware allocations.

\subsection{Q4: Multi-model AMICA}
\label{sec:multimodel-protocol}

We mixed 16 independent Laplacian sources into 16 channels using Gaussian random mixing matrices. The three-regime simulation concatenated three stationary ICA processes of 25,000 samples with different mixing matrices. The stationary control used one matrix throughout 75,000 samples. Both simulations used ten data seeds (0--9; fitting seeds 1000--1009) and $M=1,\ldots,10$ fitted models with a 2,000-iteration limit (Supplementary Table~\ref{tab:multimodel-seeds}).

We matched generating regimes to fitted models by maximizing posterior probability mass within each regime using Hungarian assignment. Within each matched regime, we matched true and estimated maps by absolute Pearson correlation. Source recovery was measured by the signal-to-interference ratio (SIR), $10\log_{10}[r^2/(1-r^2)]$, where $r$ is the correlation between matched source time courses. Map error was one minus the mean absolute correlation between matched maps (a mean here, a median in Section~\ref{sec:single-model-synthetic}). We evaluated regime classification using sample-wise maximum-posterior accuracy and the adjusted Rand index (ARI), and transition detection using F1 with one-to-one boundary matches within one second.

For real EEG, we fitted $M=1,\ldots,10$ models to complete recordings reduced to 16 principal components and normalized to unit component variance (JAX-GPU, $K=3$, iteration limit 2,000, seed~0). We analyzed Table tennis with 120 scalp channels and with a 19-channel 10--20 subset (both $n=25$), Eyes-closed rest ($n=29$), and Eyes-open rest ($n=42$). We restricted the number of models using the empirical data-sufficiency criterion $T\geq25MD^2$, with $D=16$~\citep{Hsu2018}.

For five Table tennis and five Eyes-closed rest participants, we generated phase-randomized surrogate recordings. At each positive Fourier frequency, we added the same random phase increment to all components, leaving the DC and Nyquist terms unchanged where present. This preserves amplitude spectra and cross-spectral structure while randomizing temporal phase organization~\citep{Prichard1994}. We fitted the surrogates with the same settings as the original data. Because phase randomization approximates stationary linear Gaussian processes~\citep{Theiler1992}, differences from these controls may reflect non-Gaussianity as well as non-stationarity. The stationary simulation provides a complementary non-Gaussian control.

For real EEG, we measured the in-sample log-likelihood gain relative to a single-model fit:

\begin{equation}
\Delta LL(M)=LL(M)-LL(1),
\label{eq:multimodel-delta-ll}
\end{equation}

where $LL$ is the normalized log-likelihood in nats per retained component per sample. We also calculated the effective number of models from the fitted prior model probabilities $\pi_m$:

\begin{equation}
N_{\mathrm{eff}}
=
\exp\left(-\sum_{m=1}^{M}\pi_m\log\pi_m\right).
\label{eq:effective-model-count}
\end{equation}

This quantity ranges from 1 (one model carries all probability mass) to $M$ (equal prior probabilities). It does not measure how different the mixing matrices are. The real-EEG analysis was exploratory; neither measure establishes non-stationarity, a physiologically meaningful number of models, or the presence of discrete brain states.

\section{Results}
\label{sec:results}

\subsection{Q1: Agreement with Fortran AMICA and MNE-Python interoperability}
\label{sec:results-reference-mne}

\begin{figure}[tbp]
\centering
\includegraphics[width=\linewidth]{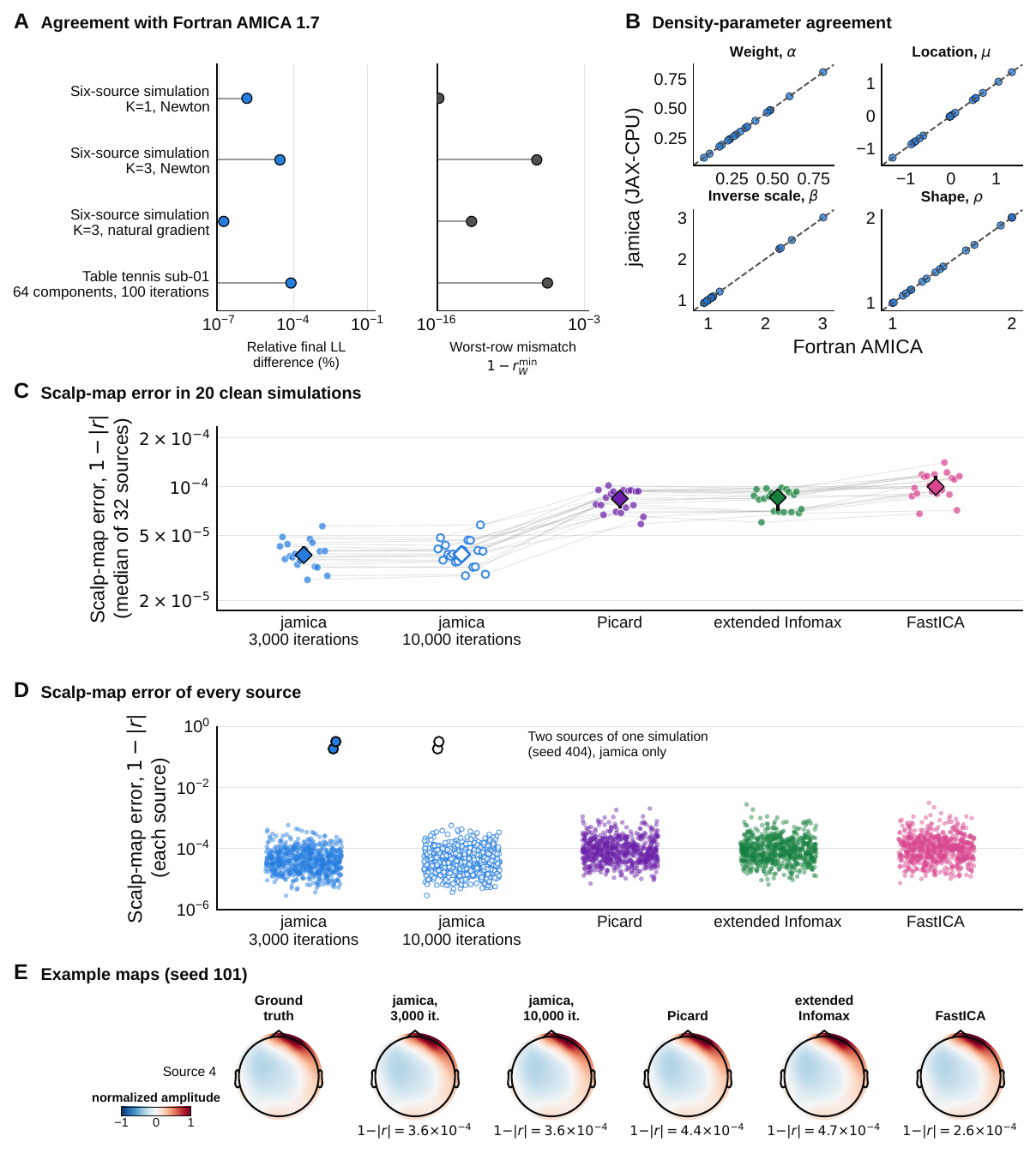}
\caption{\textbf{Numerical agreement and simulated source recovery.}
\textbf{(A)} Relative final log-likelihood (LL) differences and worst-row
mismatches ($1-r_W^{\min}$) against Fortran AMICA~1.7.
\textbf{(B)} Matched density parameters ($K=3$, Newton updates); dashed lines
indicate equality. \textbf{(C)} Scalp-map error ($1-\mathrm{median}\,|r|$)
for each of 20 clean simulations. Lines connect the same simulation;
diamonds and bars show the median and interquartile range.
\textbf{(D)} Scalp-map error ($1-|r|$) of each of the 32 sources in each
simulation. The outlined points are the two sources of seed~404 that
\texttt{jamica} recovered poorly.
\textbf{(E)} The map of seed~101 whose best estimate has the lowest
correlation, and its matched estimates (each scaled to its largest absolute
value).
Values are $1-|r|$.}
\label{fig:reference-agreement}
\end{figure}

\texttt{jamica} closely reproduced the reference Fortran
AMICA~1.7 solutions across all fixed-initialization
configurations, including the real-EEG recording
(Figure~\ref{fig:reference-agreement}A).
Relative differences in final log-likelihood remained
below \(10^{-4}\%\), and the fitted source-density
parameters showed close agreement
(Figure~\ref{fig:reference-agreement}B).
With free initialization in the six-source simulation, differences were larger,
although all matched-row correlations
remained above 0.999
(Supplementary Table~\ref{tab:parity}).
In the comparison of AMICA implementations on one recording per dataset
(Section~\ref{sec:results-runtime-memory}), the lowest matched-row correlation between Fortran AMICA
and \texttt{jamica} was 0.9993 for Table tennis, 1.0000 for Eyes-closed rest, and 0.9638 for Eyes-open rest
(Supplementary Table~\ref{tab:cross-implementation}).

Across the 25 Table tennis recordings, JAX-GPU, JAX-CPU, and
NumPy-CPU fits generally produced similar
decompositions, with median worst-row mismatches on
the order of \(10^{-6}\). Larger differences occurred
in individual recordings, with MIR differences of up
to 0.104~kbits/s. Block-wise and full-batch fits also
agreed closely on the MNE-Python sample recording
(Supplementary Table~\ref{tab:parity}).

All 83 MNE-Python interoperability tests passed,
and the median relative reconstruction residual
across the 25 Table tennis fits was
\(2.7\times10^{-15}\).

\subsection{Q2: Single-model source separation}
\label{sec:results-single-model}

\subsubsection{Recovery of simulated sources}
\label{sec:results-known-topography}

Across the 20 clean simulations, all estimators
achieved high median scalp-map correlations.
\texttt{jamica} achieved the lowest median map error
(\(3.8\times10^{-5}\)), compared with
\(8.5\times10^{-5}\) to \(1.0\times10^{-4}\)
for the three comparators
(Figure~\ref{fig:reference-agreement}C).
Increasing the iteration limit from 3,000 to 10,000
left the median error essentially unchanged.
Despite the high median recovery, \texttt{jamica}
poorly recovered two sources in one simulation
(seed~404; absolute correlations of 0.68 and 0.81)
at both iteration budgets, whereas the other
estimators recovered all maps in that simulation
with correlations above 0.996
(Figure~\ref{fig:reference-agreement}D).
The example in Figure~\ref{fig:reference-agreement}E
illustrates the close agreement between the recovered
and ground-truth maps across estimators.

In the complementary simulation benchmark, all
estimators achieved high scalp-map and time-course
correlations in clean data.
Under contamination, \texttt{jamica} at 10,000
iterations achieved median scalp-map correlations
of 0.972--0.977 and time-course correlations of
0.636--0.656 across the four conditions.
FastICA achieved the highest medians for both
measures in all four conditions
(0.985--0.986 and 0.661--0.670, respectively).
Increasing the iteration limit of \texttt{jamica}
provided little improvement.
Across estimators, scalp maps were recovered more
accurately than source time courses under
contamination
(Supplementary Table~\ref{tab:synthetic-recovery}).
\subsubsection{Real-EEG benchmark}
\label{sec:results-real-eeg}

\begin{figure}[tbp]
\centering
\includegraphics[width=\linewidth]{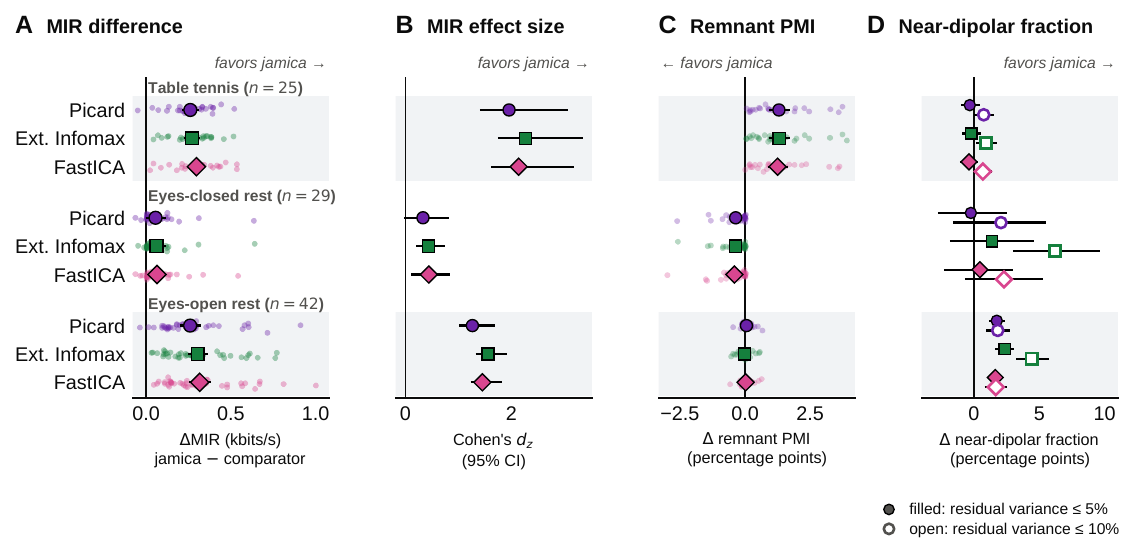}
\caption{\textbf{Single-model source separation in real EEG.}
Differences are \texttt{jamica} minus comparator.
\textbf{(A)} Mutual information reduction (MIR).
\textbf{(B)} Cohen's paired effect size ($d_z$) for MIR.
\textbf{(C)} Remnant pairwise mutual information (remnant PMI).
\textbf{(D)} Near-dipolar component fractions at residual-variance thresholds
of 5\% (filled markers) and 10\% (open markers).
Faint points in A and C show individual participants; large markers and bars show
means (or $d_z$ in B) and pointwise 95\% bootstrap confidence intervals.
Positive differences favor \texttt{jamica} in A, B, and D; negative differences
favor it in C.}
\label{fig:real-eeg-benchmark}
\end{figure}

\texttt{jamica} achieved higher mean MIR than all
three comparators in each dataset, with positive
differences in 274 of the 288 paired comparisons
(Figure~\ref{fig:real-eeg-benchmark}A).
Mean differences were largest in Table tennis
(0.261--0.297~kbits/s; \(d_z=1.96\)--\(2.27\))
and Eyes-open rest
(0.260--0.316~kbits/s; \(d_z=1.27\)--\(1.56\)),
where all six contrasts remained significant after
Holm correction (adjusted \(p\leq3.0\times10^{-9}\)).
Differences were smaller in Eyes-closed rest
(0.056--0.064~kbits/s; \(d_z=0.33\)--\(0.44\)),
and none survived correction
(adjusted \(p=0.072\)--\(0.085\);
Figure~\ref{fig:real-eeg-benchmark}B).
\begin{table}
\centering
\caption{\textbf{Paired differences in mutual information reduction (MIR).}
$\Delta$MIR denotes \texttt{jamica} minus comparator (kbits/s);
$d_z$ is Cohen's paired effect size. Pointwise 95\% confidence
intervals are based on 10,000 paired participant-level bootstrap
resamples. Two-sided paired $t$-test $p$-values were Holm-adjusted
across the nine contrasts~\citep{Holm1979}.}
\label{tab:replication}
\small
\setlength{\tabcolsep}{3pt}
\begin{tabular}{llcccc}
\toprule
Dataset & Comparator & $\Delta$MIR [95\% CI] & $d_z$ [95\% CI] & $p_{\mathrm{Holm}}$ & \shortstack{Positive $\Delta$MIR\\($n/N$)} \\
\midrule
\multirow{3}{*}{\shortstack[l]{Table tennis\\$n{=}25$}} & Picard & $+0.261$ [$0.208,\,0.311$] & $1.96$ [$1.40,\,3.07$] & $3.0{\times}10^{-9}$ & $24/25$ \\
 & Extended Infomax & $+0.271$ [$0.224,\,0.316$] & $2.27$ [$1.74,\,3.37$] & $2.7{\times}10^{-10}$ & $25/25$ \\
 & FastICA & $+0.297$ [$0.243,\,0.349$] & $2.14$ [$1.61,\,3.20$] & $7.9{\times}10^{-10}$ & $25/25$ \\
\midrule
\multirow{3}{*}{\shortstack[l]{Eyes-closed rest\\$n{=}29$}} & Picard & $+0.056$ [$-0.004,\,0.117$] & $0.33$ [$-0.03,\,0.83$] & $0.085$ & $26/29$ \\
 & Extended Infomax & $+0.062$ [$0.017,\,0.119$] & $0.44$ [$0.19,\,0.75$] & $0.072$ & $25/29$ \\
 & FastICA & $+0.064$ [$0.014,\,0.119$] & $0.44$ [$0.10,\,0.83$] & $0.072$ & $25/29$ \\
\midrule
\multirow{3}{*}{\shortstack[l]{Eyes-open rest\\$n{=}42$}} & Picard & $+0.260$ [$0.201,\,0.324$] & $1.27$ [$1.01,\,1.68$] & $1.8{\times}10^{-9}$ & $40/42$ \\
 & Extended Infomax & $+0.304$ [$0.248,\,0.366$] & $1.56$ [$1.33,\,1.93$] & $9.9{\times}10^{-12}$ & $42/42$ \\
 & FastICA & $+0.316$ [$0.255,\,0.385$] & $1.45$ [$1.24,\,1.84$] & $6.5{\times}10^{-11}$ & $42/42$ \\
\bottomrule
\end{tabular}
\end{table}

The secondary measures showed a less consistent
pattern. Despite its higher MIR, \texttt{jamica}
exhibited higher remnant PMI in Table tennis and
lower remnant PMI in Eyes-closed rest than the
three comparators. Differences in Eyes-open rest
were small, and none survived correction
(Figure~\ref{fig:real-eeg-benchmark}C).

In Eyes-open rest, near-dipolar fractions were higher
for \texttt{jamica} than for all three comparators
at both residual-variance thresholds, with all six
contrasts remaining significant after correction.
In the other datasets, only the comparison with
extended Infomax at the 10\% threshold in
Eyes-closed rest survived correction
(Figure~\ref{fig:real-eeg-benchmark}D).
Full secondary outcome estimates are reported in
Supplementary Table~\ref{tab:secondary-outcomes}.

\subsection{Q3: Runtime and memory use}
\label{sec:results-runtime-memory}

\emph{Memory saved by blocks.}
In the six paired CPU fits, blocking reduced median peak
host memory from 19.26 to 1.83~GiB (approximately 90\%;
Supplementary Figure~\ref{fig:memory-scaling}).
Five pairs produced nearly identical decompositions;
in the remaining pair, the lowest absolute correlation
between matched unmixing rows was 0.993
(Supplementary Table~\ref{tab:memory-pair-agreement}).

\begin{figure}[tbp]
\centering
\includegraphics[width=\linewidth]{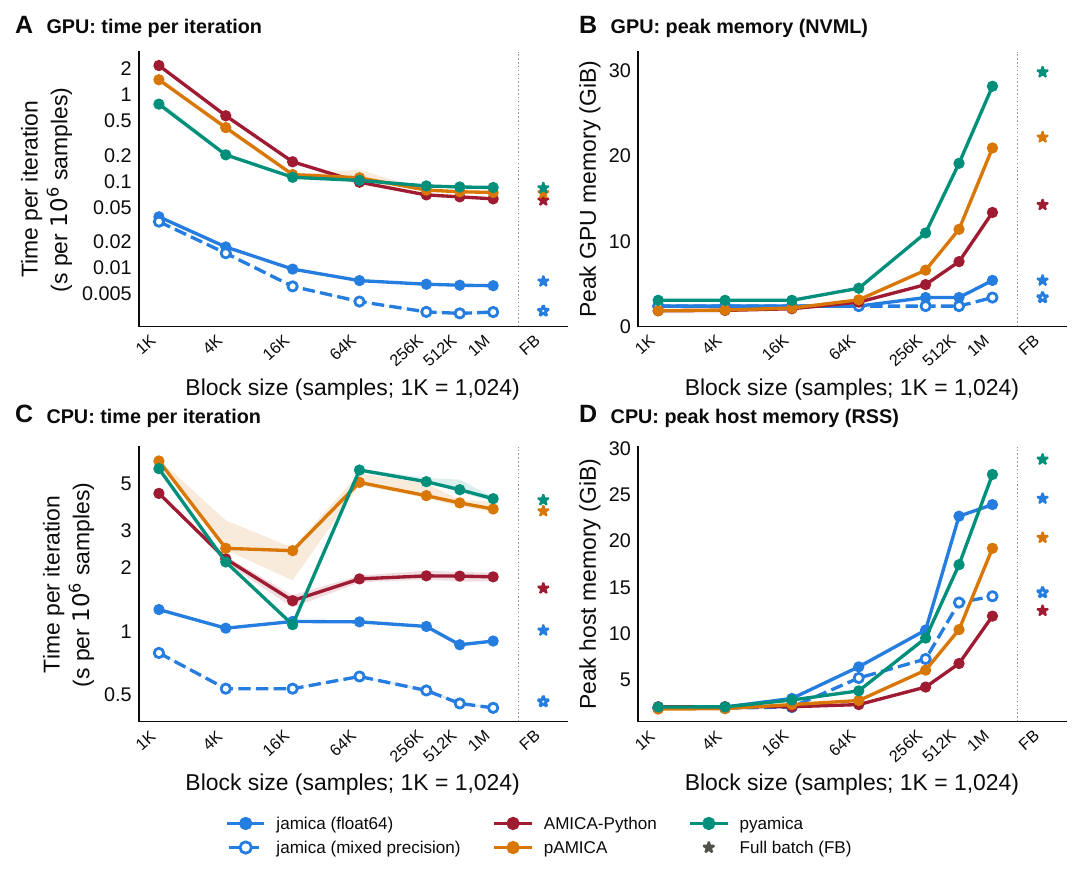}
\caption{\textbf{Runtime and memory across block sizes.}
\textbf{(A,B)} Time per iteration per million samples and peak GPU memory
(NVML) on an NVIDIA H100 (3,000 iterations).
\textbf{(C,D)} Corresponding runtime and peak host memory (RSS) on CPU
(EPYC~9655, 64 threads, 250 iterations).
Medians across 25 Table tennis recordings (20 at a block size of 1,048,576 samples).
CPU runtime bands show first-run interquartile ranges; medians include selected
reruns. Open markers denote mixed precision; stars denote full-batch fits (FB).}
\label{fig:chunk-time-memory}
\end{figure}

\emph{Block size.}
Larger GPU blocks reduced normalized iteration time,
with diminishing gains for \texttt{jamica} beyond
approximately 65,536 samples.
Both precision settings were faster than the other
Python AMICA implementations across the tested GPU
block sizes, while peak GPU memory remained below
6~GiB despite substantial increases in memory use
by the other implementations at larger blocks
(Figure~\ref{fig:chunk-time-memory}A--B; Supplementary Figure~\ref{fig:gpu-memory-decomp}).
On CPU, \texttt{jamica} exhibited less variation in
runtime across block sizes, with mixed precision
yielding the lowest normalized iteration time.
Increasing the block size from 4,096 to 524,288
samples reduced float64 runtime by approximately
17\%, but increased peak host memory from 2.01
to 22.61~GiB
(Figure~\ref{fig:chunk-time-memory}C--D).
Additional NumPy results are reported in
Supplementary Table~\ref{tab:numpy-cpu}.

\begin{figure}[tbp]
\centering
\includegraphics[width=\linewidth]{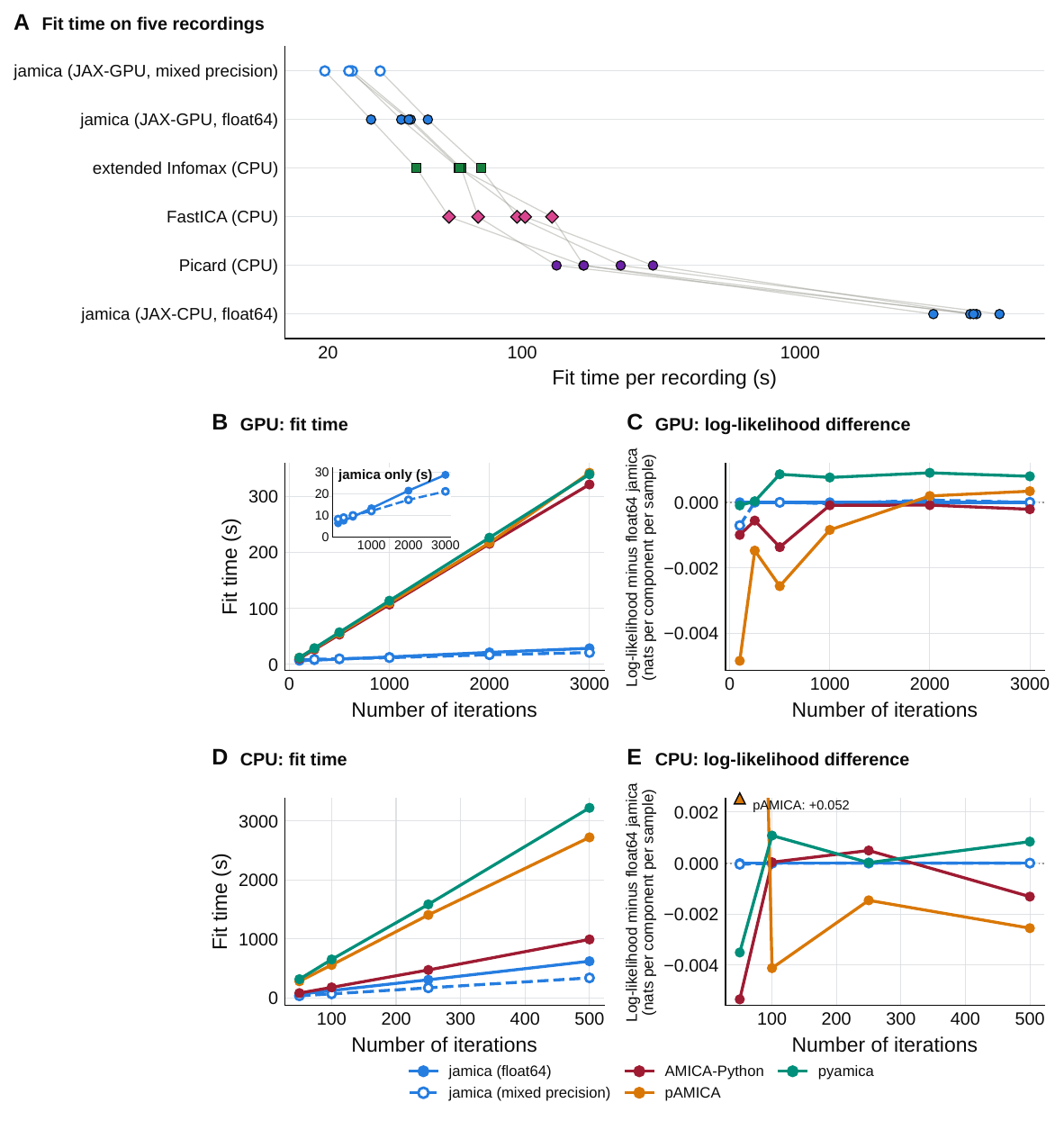}
\caption{\textbf{Fit time and the effect of the number of iterations.}
\textbf{(A)} Fit times for five Table tennis recordings; lines connect the
same recording. Hardware and stopping criteria differ across estimators.
\textbf{(B,D)} Median GPU and CPU fit times for 25 recordings with
65,536-sample blocks (64 CPU threads). The inset in B shows the two
\texttt{jamica} curves on their own scale.
\textbf{(C,E)} Differences in median final log-likelihood (nats per component per
sample) relative to
float64 \texttt{jamica} on GPU (C) or CPU (E), using each package's own
likelihood calculation. The triangle in E marks the off-scale
\texttt{pAMICA} result at 50 iterations.}
\label{fig:iterations}
\end{figure}

\emph{Fit time.}
On the five Table tennis recordings, GPU \texttt{jamica}
was faster than Picard, extended Infomax, and FastICA
(Figure~\ref{fig:iterations}A).
Float64 GPU fits took a median of 39.1~s, corresponding
to median within-recording speed-ups of 1.5--4.9-fold
over the four-core CPU comparators.
Mixed precision reduced the median GPU fit time to
24.1~s.
Conversely, float64 CPU \texttt{jamica} took a median
of 4,204~s, requiring 23--71 times as long as the
three comparators based on median within-recording
ratios.
Because hardware and stopping criteria differed between
estimators, these measurements represent practical
fit times rather than times to equivalent solutions.

\emph{Number of iterations.}
Fit time increased approximately linearly with the
number of iterations on both GPU and CPU
(Figure~\ref{fig:iterations}B,D).
In this fixed-budget sweep of 25 recordings
(65,536-sample blocks, early stopping disabled),
\texttt{jamica} exhibited lower computational costs
per iteration than the other Python AMICA
implementations on both backends.
Mixed precision was slower than float64 at 100 GPU
iterations but faster at 3,000, reducing median fit
time from 28.6 to 21.0~s (approximately 27\%).
Reported median log-likelihoods remained close between
precision settings, whereas larger differences occurred
across implementations, particularly at short iteration
budgets (Figure~\ref{fig:iterations}C,E).
The largest difference was observed for \texttt{pAMICA}
at 50 CPU iterations (+0.052~nats per component per
sample).
These likelihoods were reported by each implementation
rather than evaluated using a common objective.

\emph{Other AMICA implementations.}
At 1,000 iterations, GPU float64 \texttt{jamica}
was faster than all three other Python AMICA
implementations on each of the three recordings
(one per dataset).
On CPU, Fortran AMICA was faster than float64
\texttt{jamica} on the two 64-component recordings,
whereas block-wise mixed-precision \texttt{jamica}
had the shortest fit time on all three
(Supplementary Tables~\ref{tab:cross-implementation}
and~\ref{tab:runtime-slopes}).

\emph{Mixed precision.}
Across all 96 GPU recordings, with early stopping
enabled, mixed precision yielded median within-recording
speed-ups of 1.07--1.40-fold across the three datasets,
with little change in median MIR, remnant PMI, or
dipolarity
(Supplementary Table~\ref{tab:mixed-precision}).
Earlier stopping contributed to the shorter fits:
69 of the 96 mixed-precision fits terminated at the
learning-rate floor
(Supplementary Table~\ref{tab:mixed-stopping}).
Nevertheless, 17 recordings contained at least one
matched unmixing row with an absolute correlation
below 0.9 relative to the float64 solution.

\emph{Convergence.}
In float64, the 25 Table tennis GPU fits reached
99\% of their observed likelihood gain after a median
of 170 iterations, although likelihood continued
to increase at iteration 3,000
(Supplementary Figure~\ref{fig:convergence-supplement}).
All 96 float64 GPU \texttt{jamica} fits reached the
3,000-iteration limit without triggering early stopping,
whereas all but one conventional ICA fit terminated
before its iteration limit
(Supplementary Table~\ref{tab:stopping-status}).

\FloatBarrier
    
\subsection{Q4: Multi-model AMICA}
\label{sec:results-multimodel}

\begin{figure}[tbp]
\centering
\includegraphics[width=\linewidth]{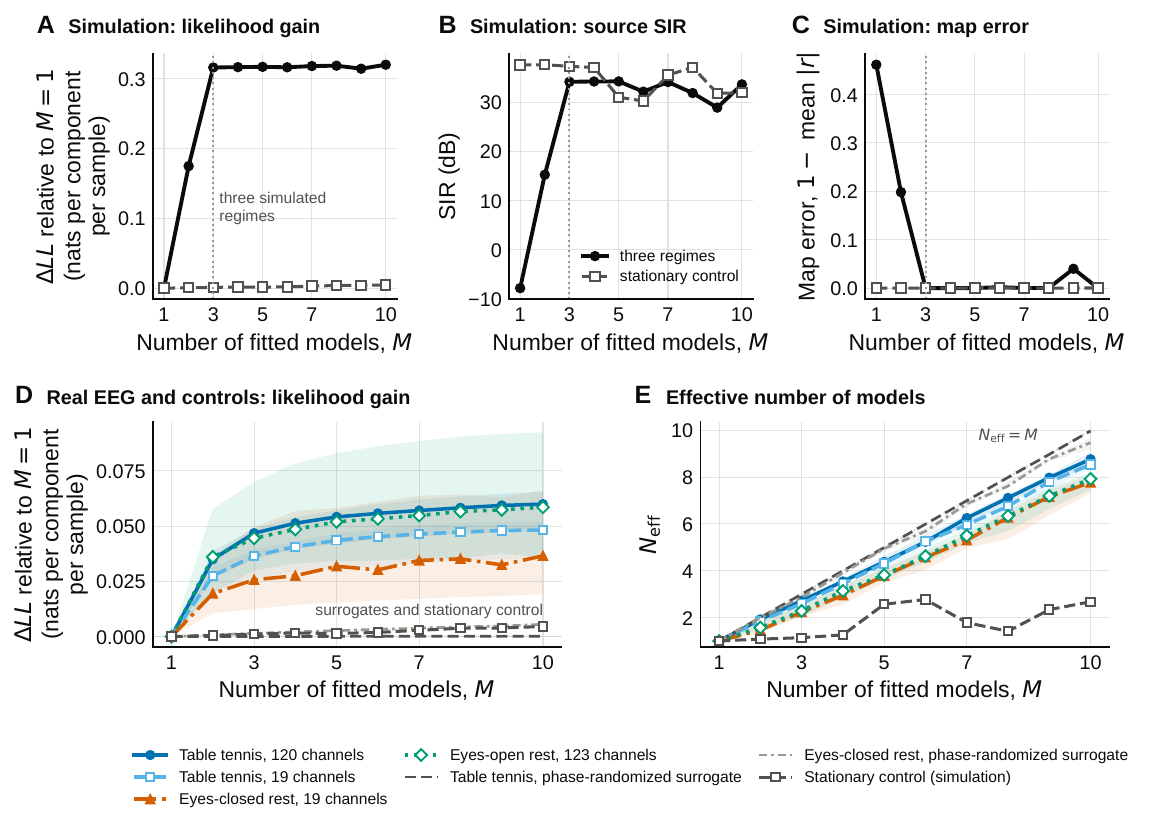}
\caption{\textbf{Multi-model AMICA in simulations and real EEG.}
\textbf{(A--C)} Likelihood gain relative to one model, source
signal-to-interference ratio (SIR), and map error for the three-regime
simulation and stationary control (seed~0; all ten seeds in
Supplementary Table~\ref{tab:multimodel-seeds}). The dotted line marks the
three simulated regimes.
\textbf{(D,E)} Likelihood gain and effective number of models
($N_{\mathrm{eff}}$) for Table tennis
($n=25$ per channel set), Eyes-closed rest ($n=29$), Eyes-open rest ($n=42$),
and phase-randomized surrogates ($n=5$ per cohort).
Cohort lines show medians; shaded bands show interquartile ranges.
The stationary control is shown for seed~0. The dotted diagonal in E
marks $N_{\mathrm{eff}}=M$.}
\label{fig:multimodel}
\end{figure}

At the generating model order (\(M=3\)), \texttt{jamica}
recovered all three mixing regimes in all ten simulations,
with a median SIR of 33.84~dB and sample-wise regime
classification accuracy of 99.94\%.
Figure~\ref{fig:multimodel}A--C illustrates the substantial
improvement in likelihood, source recovery, and mixing-map
recovery up to three models, with little additional
likelihood gain beyond this order.
Within the fixed optimization budget, the three-model fit
achieved a higher likelihood than the ten-model fit in five
of the ten simulations
(Supplementary Table~\ref{tab:multimodel-seeds}).

In real EEG, adding models yielded substantially larger
in-sample likelihood gains than in the stationary
control and phase-randomized surrogates
(Figure~\ref{fig:multimodel}D).
Gains were greatest when adding the first few models,
with diminishing returns at higher model orders.
At \(M=10\), median gains ranged from 0.037 to 0.060
nats per component per sample across the EEG datasets,
compared with median gains of at most 0.006 in the
surrogate cohorts.

In contrast, effective model counts increased with
\(M\) in both real EEG and phase-randomized surrogates
(Figure~\ref{fig:multimodel}E).
At \(M=10\), median effective model counts ranged from
7.77 to 8.77 across the EEG datasets, compared with
9.48 and 9.98 in the surrogate cohorts.
Thus, a high effective model count was not necessarily
accompanied by a substantial likelihood gain.
These comparisons remain descriptive given the small
surrogate cohorts (\(n=5\) each;
Supplementary Table~\ref{tab:multimodel-summary}).

\FloatBarrier
\section{Discussion}
\label{sec:discussion}

With \texttt{jamica}, we aimed to make AMICA more
accessible within Python without changing its
underlying statistical model.
The close agreement with reference Fortran AMICA
in the tested configurations and interoperability
with MNE-Python support its use as an alternative
implementation.
The computational benchmarks demonstrate that
the cost of AMICA estimation can be substantially
reduced, while the source-separation experiments
highlight the importance of the criteria used to
evaluate the resulting decompositions.

The greater mutual information reduction achieved by
AMICA is consistent with previous comparisons of
ICA algorithms for EEG~\citep{Delorme2012,Frank2022}.
A potential advantage of AMICA is the flexibility
of its adaptive source-density models, although
our comparisons do not isolate the contribution
of density estimation from that of optimization.
Moreover, MIR was evaluated in-sample and is closely
related to the statistical independence objective
underlying AMICA.
Greater MIR therefore does not independently
establish more accurate recovery of physiological
sources.
The differences in MIR were most pronounced in the
two high-density datasets, but dimensionality,
recording duration, and experimental condition
differed between datasets.
Given the influence of data quantity on AMICA
decomposition quality~\citep{Frank2025},
systematically varying recording duration and
dimensionality within the same recordings would
help determine the conditions under which its
separation advantage emerges.

Greater MIR was not consistently accompanied by
lower remnant PMI or higher dipolarity.
In Table tennis, AMICA achieved greater MIR while
leaving more pairwise dependence than the other
ICA estimators.
Although previous studies have reported associations
between statistical independence and dipolarity
~\citep{Delorme2012,Frank2022},
these measures characterize different properties
of a decomposition.
Our simulations further illustrate this distinction:
FastICA achieved the highest median source recovery
under contamination, and accurate scalp maps did
not necessarily imply accurate source time courses.
This distinction is particularly relevant to mobile
EEG, where movement-related artifacts can occasionally
produce apparently intracranial source estimates
~\citep{Snyder2015}.
Validation using independently measured artifacts
and known neural signals
~\citep{Richer2020,Gonsisko2023}
would help establish whether differences in statistical
separation translate into more effective artifact
removal and preservation of neural activity.
The choice of ICA method should therefore depend
on the intended application rather than on a
single measure of separation quality.

The computational advantages of \texttt{jamica}
are particularly relevant to long EEG recordings.
Block-wise computation reduces memory requirements
while retaining full-batch estimation, and the
implementation exhibited lower computational costs
per iteration than the tested alternative Python
AMICA implementations on both CPU and GPU.
The different effects of block size on runtime
and memory use motivate hardware-dependent block
selection.
Nevertheless, conventional ICA methods remained
considerably faster than float64 \texttt{jamica}
on CPU under the tested configurations.
Differences in stopping criteria also prevent
the observed fit times from being interpreted as
times to equivalent solutions, and cross-package
likelihood comparisons relied on implementation-
reported values rather than a common evaluator.
Beyond shortening individual fits, reducing
computational costs makes systematic exploration
of AMICA configurations and decomposition
reproducibility more feasible.

An important practical question is how to determine
whether an AMICA decomposition is sufficiently
optimized for its intended application.
Although most of the observed likelihood gain
occurred within the first few hundred iterations,
extending optimization did not resolve the poor
recovery of two sources in one clean simulation.
Similarly, mixed precision reduced runtime with
little change in median separation measures,
but individual unmixing rows differed substantially
from their float64 counterparts in some recordings.
Earlier termination also contributed to the
mixed-precision speed-ups.
These findings distinguish objective convergence
from the stability and accuracy of individual
components.
Future work could examine whether component stability
across iterations, initializations, and data subsets
provides a useful complement to likelihood-based
stopping criteria.

Multi-model AMICA extends ICA by allowing different
models to account for different subsets of the
observations, providing a framework for investigating
changes in EEG statistics~\citep{Hsu2018}.
Our simulations demonstrate that accurate recovery
of distinct mixing regimes is possible, but the
real-EEG results raise questions about how these
models should be interpreted.
Additional models may capture changes in spatial
mixing, source distributions, or artifact structure,
or may simply provide a more flexible approximation
of the overall data distribution.
Because these explanations are not mutually exclusive,
systematically manipulating mixing matrices and
source statistics independently would help clarify
the conditions under which distinct generating
regimes can be identified.

Model-order selection remains a related challenge.
The likelihood gains in the three-regime simulation
largely saturated at the generating model order,
whereas the real-EEG gains showed no comparably
clear indication of an underlying number of regimes.
Furthermore, the high effective model counts
observed in phase-randomized surrogates demonstrate
that balanced model utilization need not imply
substantial likelihood improvement.
The effective number of models does not quantify
their distinctness, and phase randomization alters
higher-order statistics as well as temporal
organization.
Consequently, neither measure establishes the
presence or number of physiological states.
Future investigations should examine the interaction
between the number of ICA models and the flexibility
of their source densities, assess similarities
between fitted models, and evaluate likelihood gains
on held-out recordings or temporally separated
data segments.

The temporal interpretation of AMICA models also
requires further consideration.
Accurate sample-wise regime classification in our
simulations coexisted with poor detection of
transition boundaries.
Because the standard AMICA objective does not
explicitly model temporal dependencies between
successive model assignments, fluctuations in
posterior probabilities need not correspond to
genuine transitions in the underlying generating
process.
As previously suggested by \citet{Hsu2018},
incorporating explicit temporal structure into
multi-model ICA may improve the characterization
of state dynamics.
Comparisons of temporal smoothing and probabilistic
transition models, together with simulations
containing gradual and recurrent regime changes,
would help establish the temporal resolution and
reliability of such estimates.
In real EEG, validation against independent
behavioral and physiological measurements is
particularly important for distinguishing neural
dynamics from changes in artifact structure.

Taken together, our results support \texttt{jamica}
as a computationally efficient Python implementation
of AMICA and provide a basis for more systematic
investigation of single- and multi-model ICA.
They also highlight three unresolved issues:
the relationship between statistical separation
and physiological source recovery, the reliability
of individual components, and the identifiability
and temporal interpretation of multiple ICA models.
Addressing these questions will be important
for extending AMICA beyond conventional artifact
removal toward the characterization of dynamic
EEG-generating processes.

By making AMICA available within existing Python
workflows and reducing its computational requirements,
\texttt{jamica} facilitates both its routine application
and further investigation of adaptive ICA models.

\FloatBarrier

\section*{Software and Data Availability}
\label{sec:availability}

\texttt{jamica} is open-source software distributed under
the BSD-3-Clause license. The source code and tests are
available at \url{https://github.com/snesmaeili/jamica},
with releases distributed through PyPI and conda-forge.
Documentation, tutorials, and an API reference are
available at \url{https://snesmaeili.github.io/jamica/}.
Software releases are archived on Zenodo
(\href{https://doi.org/10.5281/zenodo.21817485}
{10.5281/zenodo.21817485}).

The benchmarks reported in this study used
\texttt{jamica} version 0.4.0 at commit \texttt{0820572}.
The benchmark code, simulation procedures, modified
Fortran reference implementation, environment
configurations, and scripts for reproducing the figures
and tables are available at
\url{https://github.com/snesmaeili/jamica-benchmark}.
Exact software versions, commit identifiers, and
experimental settings are recorded in the corresponding
run manifests. The aggregated benchmark results and
associated provenance records will be deposited on Zenodo
upon publication.

All empirical EEG data used in this study are publicly
available through OpenNeuro: Real World Table Tennis
(ds004505, v1.0.4)~\citep{OpenNeuro_ds004505},
Eyes-closed rest (ds004504, v1.0.6)
~\citep{OpenNeuro_ds004504}, and Eyes-open rest
(ds004621, v1.0.4)~\citep{OpenNeuro_ds004621}.
The MNE-Python sample dataset was used for additional
numerical validation and simulated EEG generation.

\section*{Competing Interests}
The authors declare no competing financial or non-financial interests.

\section*{Ethics and Data Reuse}
This study used simulated data and previously collected,
publicly available EEG recordings. No new participants
were recruited and no new human-participant data were
collected. The three OpenNeuro datasets were released
under the Creative Commons CC0 1.0 public-domain
dedication. Ethical approval and informed consent
procedures for the original data collection are
described in the corresponding publications
~\citep{Studnicki2022,Studnicki2023,Miltiadous2023,Dzianok2022}.

\section*{Author Contributions}
S.E.: Conceptualization, Methodology, Software,
Investigation, Formal analysis, Writing -- original draft,
Writing -- review \& editing.

H.A.: Software, Writing -- review \& editing.

Y.J.M.R.: Software, Visualization,
Writing -- review \& editing.

K.J.: Supervision, Resources,
Writing -- review \& editing.
\section*{Funding}
S.E. was supported by a doctoral scholarship from the
Fonds de recherche du Qu\'ebec -- Nature et technologies
(FRQNT; award no.~328540).

\section*{Acknowledgements}
We thank Daniel McCloy and Eric Larson for their support
and guidance during the integration of \texttt{jamica}
into MNE-Python. We also thank the researchers and
participants who contributed to the publicly available
EEG datasets used in this study, and the open-source
scientific Python community.

This research was enabled in part by computational
resources provided by the Digital Research Alliance
of Canada (\url{https://alliancecan.ca}).
\bibliographystyle{unsrtnat}
\bibliography{references}

\clearpage
\raggedbottom
\section*{Supplementary Figures}
\label{sec:supplementary}
\renewcommand{\thefigure}{S\arabic{figure}}
\setcounter{figure}{0}

\begin{figure}[htbp]
\centering
\definecolor{jmQone}{HTML}{3B6EA8}\definecolor{jmQtwo}{HTML}{2E8A5C}%
\definecolor{jmQthree}{HTML}{B8742A}\definecolor{jmQfour}{HTML}{8A4FA3}%
\newcommand{\jmhead}[3]{\begin{tcolorbox}[colback=#1,colframe=#1,coltext=white,arc=2pt,boxrule=0pt,left=2pt,right=2pt,top=2pt,bottom=2pt,boxsep=0pt,before skip=0pt,after skip=0pt,height=1.05cm,fontupper=\scriptsize\raggedright]\textbf{#2}\\#3\end{tcolorbox}}%
\newcommand{\jmexp}[4]{\begin{tcolorbox}[colback=#1!7,colframe=#1,coltext=black,arc=2pt,boxrule=0.5pt,left=2pt,right=2pt,top=1pt,bottom=1pt,boxsep=0pt,nobeforeafter,box align=top,fontupper=\scriptsize\raggedright]\textbf{#2}\\{\color{black!65}#3\ \textperiodcentered\ #4}\end{tcolorbox}\par\vspace{2pt}}%
\newcommand{\jmdata}[2]{\scriptsize\raggedright\textbf{#1}\newline{\color{black!65}#2}}%
\scriptsize
\setlength{\tabcolsep}{2pt}
\renewcommand{\arraystretch}{1.0}
\begin{tabular}{@{}p{0.155\linewidth}p{0.19\linewidth}p{0.19\linewidth}p{0.235\linewidth}p{0.19\linewidth}@{}}
 & \jmhead{jmQone}{Q1 Agreement}{Matches Fortran AMICA? Works in MNE-Python?}
 & \jmhead{jmQtwo}{Q2 Source separation}{Compared with Picard, extended Infomax, FastICA}
 & \jmhead{jmQthree}{Q3 Runtime and memory}{Time and memory; block size, precision, iterations}
 & \jmhead{jmQfour}{Q4 Multi-model AMICA}{Recovery of changes in mixing} \\[2pt]
\multicolumn{5}{@{}l}{\textit{Simulated and test data}}\\
\midrule
\jmdata{Six-source simulation}{known mixing}
 & \jmexp{jmQone}{vs Fortran AMICA 1.7}{3 configurations; 5 free-initialization seeds}{\textbf{Fig.~\ref{fig:reference-agreement}A--B}; Tab.~\ref{tab:parity}} & & & \\
\jmdata{Simulated EEG}{32 sources, 59 channels, 20 simulations}
 & & \jmexp{jmQtwo}{Scalp-map recovery}{clean data}{\textbf{Fig.~\ref{fig:reference-agreement}C--E}}
     \jmexp{jmQtwo}{Noise, EOG, ECG}{4 conditions}{Tab.~\ref{tab:synthetic-recovery}} & & \\
\jmdata{Three-regime simulation}{16 sources, 10 simulations}
 & & & & \jmexp{jmQfour}{Regime recovery, 1 to 10 models}{10 simulations + controls}{\textbf{Fig.~\ref{fig:multimodel}A--C}; Tab.~\ref{tab:multimodel-seeds}} \\
\jmdata{MNE sample data}{30 components}
 & \jmexp{jmQone}{Full batch vs blocks}{$n=1$}{Section~\ref{sec:results-reference-mne}} & & & \\[2pt]
\multicolumn{5}{@{}l}{\textit{Real EEG (OpenNeuro; Table~\ref{tab:datasets-configs})}}\\
\midrule
\jmdata{Table tennis}{mobile, 120 channels, $n=25$}
 & \jmexp{jmQone}{vs Fortran}{$n=1$}{Tab.~\ref{tab:parity}}
   \jmexp{jmQone}{Three backends}{$n=25$}{Tab.~\ref{tab:parity}}
   \jmexp{jmQone}{MNE workflows}{83 tests}{Section~\ref{sec:results-reference-mne}}
 & \jmexp{jmQtwo}{MIR, PMI, dipolarity}{$n=25$}{\textbf{Fig.~\ref{fig:real-eeg-benchmark}; Table~\ref{tab:replication}}}
 & \jmexp{jmQthree}{Fit time}{$n=5$}{\textbf{Fig.~\ref{fig:iterations}A}}
   \jmexp{jmQthree}{Memory saved by blocks}{$n=6$}{Fig.~\ref{fig:memory-scaling}}
   \jmexp{jmQthree}{Block size, iterations}{$n=25$}{\textbf{Figs.~\ref{fig:chunk-time-memory}, \ref{fig:iterations}B--E}}
   \jmexp{jmQthree}{Other AMICA packages}{$n=1$}{Tab.~\ref{tab:cross-implementation}}
   \jmexp{jmQthree}{Mixed precision}{$n=25$}{Tab.~\ref{tab:mixed-precision}}
 & \jmexp{jmQfour}{1 to 10 models, 120 or 19 channels}{$n=25$ per channel set}{\textbf{Fig.~\ref{fig:multimodel}D--E}; Tab.~\ref{tab:multimodel-summary}}
   \jmexp{jmQfour}{Phase-randomized surrogates}{$n=5$}{\textbf{Fig.~\ref{fig:multimodel}D--E}} \\
\jmdata{Eyes-closed rest}{19 channels, $n=29$}
 & & \jmexp{jmQtwo}{MIR, PMI, dipolarity}{$n=29$}{\textbf{Fig.~\ref{fig:real-eeg-benchmark}; Table~\ref{tab:replication}}}
 & \jmexp{jmQthree}{Other AMICA packages}{$n=1$}{Tab.~\ref{tab:cross-implementation}}
   \jmexp{jmQthree}{Mixed precision}{$n=29$}{Tab.~\ref{tab:mixed-precision}}
 & \jmexp{jmQfour}{1 to 10 models}{$n=29$}{\textbf{Fig.~\ref{fig:multimodel}D--E}}
   \jmexp{jmQfour}{Phase-randomized surrogates}{$n=5$}{\textbf{Fig.~\ref{fig:multimodel}D--E}} \\
\jmdata{Eyes-open rest}{123 channels, $n=42$}
 & & \jmexp{jmQtwo}{MIR, PMI, dipolarity}{$n=42$}{\textbf{Fig.~\ref{fig:real-eeg-benchmark}; Table~\ref{tab:replication}}}
 & \jmexp{jmQthree}{Other AMICA packages}{$n=1$}{Tab.~\ref{tab:cross-implementation}}
   \jmexp{jmQthree}{Mixed precision}{$n=42$}{Tab.~\ref{tab:mixed-precision}}
 & \jmexp{jmQfour}{1 to 10 models}{$n=42$}{\textbf{Fig.~\ref{fig:multimodel}D--E}} \\
\bottomrule
\end{tabular}
\caption{\textbf{Complete experimental design.}
Extension of Figure~\ref{fig:experiment-map} showing all analyses.
Boxes identify experiments, sample sizes, and result locations.
Bold references indicate main-text figures and tables; S-numbered references
indicate supplementary material. MIR: mutual information reduction;
PMI: remnant pairwise mutual information.}
\label{fig:experiment-map-full}
\end{figure}

\begin{figure}[htbp]
    \centering
    \includegraphics[width=\linewidth]{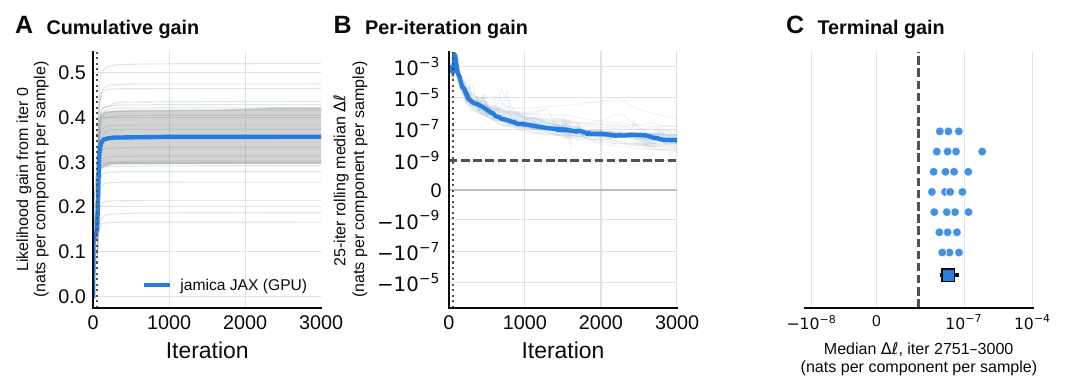}
\caption{\textbf{Likelihood progression in 25 Table tennis recordings}
(float64 JAX-GPU). \textbf{(A)} Cumulative log-likelihood gain from iteration~0.
\textbf{(B)} Rolling median gain per iteration (25-iteration window).
Blue lines show cohort medians; gray lines show individual recordings.
\textbf{(C)} Median gain over the final 250 iterations for each recording;
the square and bar show the cohort median and interquartile range.
Dashed lines in B and C indicate the $10^{-9}$ stopping tolerance.}
    \label{fig:convergence-supplement}
\end{figure}

\begin{figure}[tbp]
    \centering
    \includegraphics[width=\linewidth]{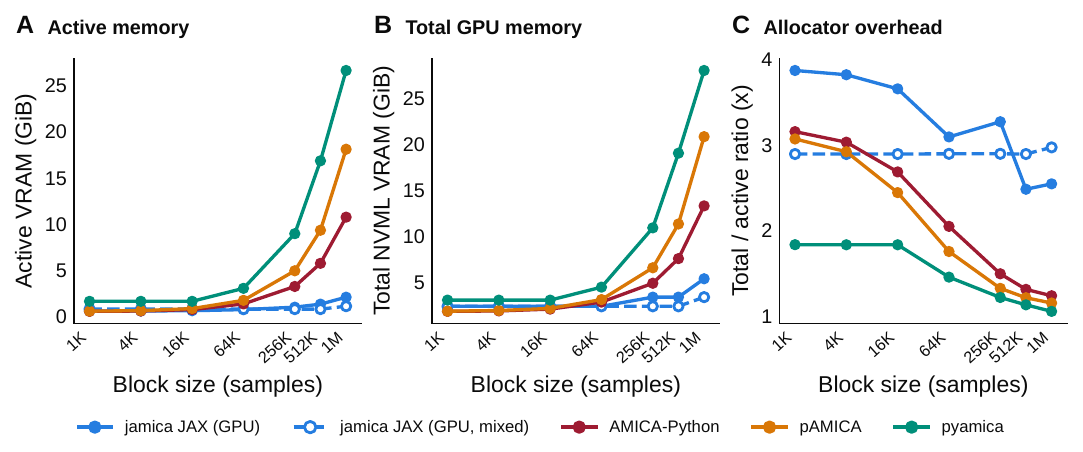}
\caption{\textbf{GPU memory across block sizes.}
\textbf{(A)} Peak active memory reported by framework allocators.
\textbf{(B)} Peak whole-device memory measured by NVIDIA Management Library
(NVML). \textbf{(C)} Ratio of total to active memory, not a direct measure of
allocator overhead. Medians across Table tennis recordings on an NVIDIA H100.
Open markers denote mixed precision.}    \label{fig:gpu-memory-decomp}
\end{figure}

\begin{figure}[tbp]
    \centering
    \includegraphics[width=0.6\linewidth]{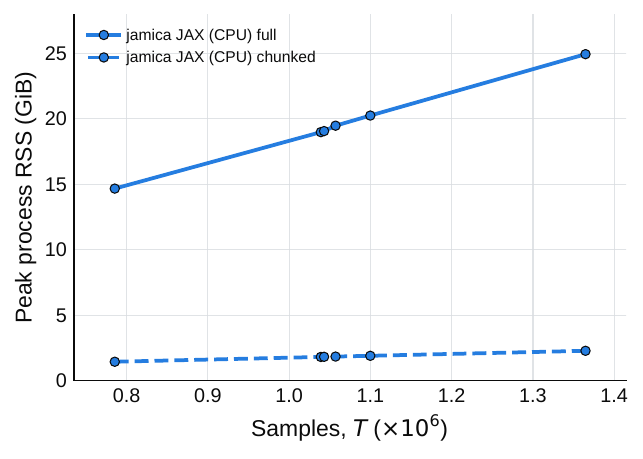}
\caption{\textbf{Host memory with and without blocking.}
Peak process resident set size (RSS) for six Table tennis recordings
(float64 JAX-CPU, 64 components, 60 iterations).
Solid and dashed lines show full-batch and block-wise fits (4,096-sample
blocks), respectively. Numerical agreement is reported in Supplementary
Table~\ref{tab:memory-pair-agreement}.}

    \label{fig:memory-scaling}
\end{figure}

\clearpage
\section*{Supplementary Tables}
\renewcommand{\thetable}{S\arabic{table}}
\setcounter{table}{0}

\begin{table}[htbp]
\centering
\caption{\textbf{Paired differences in real-EEG outcomes.}
Differences are \texttt{jamica} minus comparator, with pointwise
95\% participant-level bootstrap confidence intervals and paired
effect sizes ($d_z$). Positive differences favor \texttt{jamica}
for MIR and near-dipolar fractions; negative differences favor it
for remnant PMI. Two-sided paired $t$-test $p$-values are Holm-adjusted
within each metric family. Only MIR contrasts were primary.}
\label{tab:secondary-outcomes}
\scriptsize
\setlength{\tabcolsep}{2pt}
\resizebox{\linewidth}{!}{%
\begin{tabular}{llccccc}
\toprule
Dataset & Comparator & $\Delta$ [95\% CI] & $d_z$ [95\% CI] & \shortstack{Favoring\\\texttt{jamica}, $n/N$} & \shortstack{$p$ unadjusted\\$t$; Wilcoxon} & $p_{\mathrm{adj}}$ \\
\midrule
\multicolumn{7}{l}{\emph{Complete MIR (kbits/s) --- \emph{primary, confirmatory}; positive favors \texttt{jamica}}}\\
\addlinespace[1pt]
\multirow{3}{*}{\shortstack[l]{Table tennis\\$n{=}25$}} & Picard & $+0.261$ [$+0.208$, $+0.311$] & $+1.96$ [$+1.40$, $+3.07$] & $24/25$ & $7.5{\times}10^{-10}$; $1.8{\times}10^{-7}$ & $3.0{\times}10^{-9}$ \\
 & Extended Infomax & $+0.271$ [$+0.224$, $+0.316$] & $+2.27$ [$+1.74$, $+3.37$] & $25/25$ & $3.9{\times}10^{-11}$; $6.0{\times}10^{-8}$ & $2.7{\times}10^{-10}$ \\
 & FastICA & $+0.297$ [$+0.243$, $+0.349$] & $+2.14$ [$+1.61$, $+3.20$] & $25/25$ & $1.3{\times}10^{-10}$; $6.0{\times}10^{-8}$ & $7.9{\times}10^{-10}$ \\
\addlinespace[2pt]
\multirow{3}{*}{\shortstack[l]{Eyes-closed rest\\$n{=}29$}} & Picard & $+0.056$ [$-0.004$, $+0.117$] & $+0.33$ [$-0.03$, $+0.83$] & $26/29$ & 0.085; $3.7{\times}10^{-4}$ & 0.085 \\
 & Extended Infomax & $+0.062$ [$+0.017$, $+0.119$] & $+0.44$ [$+0.19$, $+0.75$] & $25/29$ & 0.026; 0.001 & 0.072 \\
 & FastICA & $+0.064$ [$+0.014$, $+0.119$] & $+0.44$ [$+0.10$, $+0.83$] & $25/29$ & 0.024; $8.9{\times}10^{-4}$ & 0.072 \\
\addlinespace[2pt]
\multirow{3}{*}{\shortstack[l]{Eyes-open rest\\$n{=}42$}} & Picard & $+0.260$ [$+0.201$, $+0.324$] & $+1.27$ [$+1.01$, $+1.68$] & $40/42$ & $3.5{\times}10^{-10}$; $7.7{\times}10^{-11}$ & $1.8{\times}10^{-9}$ \\
 & Extended Infomax & $+0.304$ [$+0.248$, $+0.366$] & $+1.56$ [$+1.33$, $+1.93$] & $42/42$ & $1.1{\times}10^{-12}$; $4.5{\times}10^{-13}$ & $9.9{\times}10^{-12}$ \\
 & FastICA & $+0.316$ [$+0.255$, $+0.385$] & $+1.45$ [$+1.24$, $+1.84$] & $42/42$ & $8.1{\times}10^{-12}$; $4.5{\times}10^{-13}$ & $6.5{\times}10^{-11}$ \\
\midrule
\multicolumn{7}{l}{\emph{Remnant PMI (percentage points) --- \emph{secondary, descriptive}; \textbf{negative} favors \texttt{jamica}}}\\
\addlinespace[1pt]
\multirow{3}{*}{\shortstack[l]{Table tennis\\$n{=}25$}} & Picard & $+1.303$ [$+0.918$, $+1.722$] & $+1.23$ [$+0.99$, $+1.66$] & $0/25$ & $2.4{\times}10^{-6}$; $6.0{\times}10^{-8}$ & $2.1{\times}10^{-5}$ \\
 & Extended Infomax & $+1.313$ [$+0.914$, $+1.749$] & $+1.20$ [$+0.95$, $+1.64$] & $0/25$ & $3.4{\times}10^{-6}$; $6.0{\times}10^{-8}$ & $2.6{\times}10^{-5}$ \\
 & FastICA & $+1.250$ [$+0.871$, $+1.659$] & $+1.20$ [$+0.96$, $+1.63$] & $1/25$ & $3.3{\times}10^{-6}$; $1.2{\times}10^{-7}$ & $2.6{\times}10^{-5}$ \\
\addlinespace[2pt]
\multirow{3}{*}{\shortstack[l]{Eyes-closed rest\\$n{=}29$}} & Picard & $-0.360$ [$-0.590$, $-0.177$] & $-0.62$ [$-0.89$, $-0.47$] & $27/29$ & 0.002; $3.3{\times}10^{-7}$ & 0.012 \\
 & Extended Infomax & $-0.371$ [$-0.603$, $-0.185$] & $-0.63$ [$-0.90$, $-0.48$] & $26/29$ & 0.002; $5.2{\times}10^{-8}$ & 0.012 \\
 & FastICA & $-0.408$ [$-0.667$, $-0.202$] & $-0.62$ [$-0.91$, $-0.48$] & $27/29$ & 0.002; $7.1{\times}10^{-8}$ & 0.012 \\
\addlinespace[2pt]
\multirow{3}{*}{\shortstack[l]{Eyes-open rest\\$n{=}42$}} & Picard & $+0.055$ [$+0.002$, $+0.111$] & $+0.30$ [$+0.01$, $+0.61$] & $14/42$ & 0.056; 0.029 & 0.17 \\
 & Extended Infomax & $-0.014$ [$-0.080$, $+0.052$] & $-0.06$ [$-0.39$, $+0.24$] & $23/42$ & 0.69; 0.61 & 0.88 \\
 & FastICA & $+0.023$ [$-0.034$, $+0.083$] & $+0.12$ [$-0.19$, $+0.42$] & $23/42$ & 0.44; 0.64 & 0.88 \\
\midrule
\multicolumn{7}{l}{\emph{Near-dipolar fraction, $5\%$ residual variance (percentage points) --- \emph{secondary, descriptive}; positive favors \texttt{jamica}}}\\
\addlinespace[1pt]
\multirow{3}{*}{\shortstack[l]{Table tennis\\$n{=}25$}} & Picard & $-0.312$ [$-1.000$, $+0.438$] & $-0.16$ [$-0.79$, $+0.20$] & $5/25$ & 0.42; 0.19 & 1.00 \\
 & Extended Infomax & $-0.188$ [$-0.875$, $+0.500$] & $-0.10$ [$-0.55$, $+0.29$] & $7/25$ & 0.61; 0.48 & 1.00 \\
 & FastICA & $-0.375$ [$-1.062$, $+0.375$] & $-0.20$ [$-0.64$, $+0.18$] & $5/25$ & 0.33; 0.27 & 1.00 \\
\addlinespace[2pt]
\multirow{3}{*}{\shortstack[l]{Eyes-closed rest\\$n{=}29$}} & Picard & $-0.230$ [$-2.759$, $+2.299$] & $-0.03$ [$-0.44$, $+0.33$] & $8/29$ & 0.87; 0.68 & 1.00 \\
 & Extended Infomax & $+1.379$ [$-1.839$, $+4.598$] & $+0.15$ [$-0.23$, $+0.51$] & $10/29$ & 0.41; 0.41 & 1.00 \\
 & FastICA & $+0.460$ [$-2.299$, $+2.989$] & $+0.06$ [$-0.30$, $+0.47$] & $8/29$ & 0.74; 0.53 & 1.00 \\
\addlinespace[2pt]
\multirow{3}{*}{\shortstack[l]{Eyes-open rest\\$n{=}42$}} & Picard & $+1.749$ [$+1.153$, $+2.344$] & $+0.88$ [$+0.63$, $+1.21$] & $25/42$ & $1.2{\times}10^{-6}$; $1.6{\times}10^{-5}$ & $9.3{\times}10^{-6}$ \\
 & Extended Infomax & $+2.344$ [$+1.637$, $+3.088$] & $+0.98$ [$+0.74$, $+1.30$] & $29/42$ & $1.4{\times}10^{-7}$; $3.5{\times}10^{-6}$ & $1.3{\times}10^{-6}$ \\
 & FastICA & $+1.637$ [$+1.079$, $+2.232$] & $+0.83$ [$+0.60$, $+1.12$] & $25/42$ & $3.6{\times}10^{-6}$; $2.0{\times}10^{-5}$ & $2.5{\times}10^{-5}$ \\
\midrule
\multicolumn{7}{l}{\emph{Near-dipolar fraction, $10\%$ residual variance (percentage points) --- \emph{secondary, descriptive}; positive favors \texttt{jamica}}}\\
\addlinespace[1pt]
\multirow{3}{*}{\shortstack[l]{Table tennis\\$n{=}25$}} & Picard & $+0.750$ [$+0.000$, $+1.500$] & $+0.39$ [$+0.00$, $+0.82$] & $12/25$ & 0.063; 0.054 & 0.25 \\
 & Extended Infomax & $+0.938$ [$+0.188$, $+1.750$] & $+0.46$ [$+0.10$, $+0.89$] & $12/25$ & 0.029; 0.026 & 0.14 \\
 & FastICA & $+0.688$ [$+0.000$, $+1.375$] & $+0.39$ [$+0.00$, $+0.86$] & $13/25$ & 0.061; 0.054 & 0.25 \\
\addlinespace[2pt]
\multirow{3}{*}{\shortstack[l]{Eyes-closed rest\\$n{=}29$}} & Picard & $+2.069$ [$-1.609$, $+5.747$] & $+0.20$ [$-0.16$, $+0.66$] & $13/29$ & 0.28; 0.29 & 0.32 \\
 & Extended Infomax & $+6.207$ [$+2.989$, $+9.655$] & $+0.67$ [$+0.40$, $+1.01$] & $17/29$ & 0.001; 0.003 & 0.007 \\
 & FastICA & $+2.299$ [$-0.690$, $+5.517$] & $+0.27$ [$-0.10$, $+0.62$] & $12/29$ & 0.16; 0.32 & 0.32 \\
\addlinespace[2pt]
\multirow{3}{*}{\shortstack[l]{Eyes-open rest\\$n{=}42$}} & Picard & $+1.823$ [$+0.893$, $+2.827$] & $+0.58$ [$+0.32$, $+0.89$] & $26/42$ & $5.7{\times}10^{-4}$; $7.1{\times}10^{-4}$ & 0.005 \\
 & Extended Infomax & $+4.427$ [$+3.237$, $+5.729$] & $+1.05$ [$+0.83$, $+1.47$] & $32/42$ & $3.3{\times}10^{-8}$; $6.5{\times}10^{-7}$ & $2.9{\times}10^{-7}$ \\
 & FastICA & $+1.674$ [$+0.781$, $+2.567$] & $+0.57$ [$+0.27$, $+0.95$] & $25/42$ & $6.4{\times}10^{-4}$; 0.001 & 0.005 \\
\bottomrule
\end{tabular}%
}
\end{table}

\begin{table}[htbp]
\centering
\caption{\textbf{Stopping status by estimator and dataset.}
Reached limit counts fits that ran to their iteration limit.
Because stopping criteria and iteration limits differ, these counts do not
establish a convergence ranking.}
\label{tab:stopping-status}
\footnotesize
\setlength{\tabcolsep}{2.8pt}
\begin{tabular}{llccc}
\toprule
Method & Stopping criterion (tolerance) & \shortstack{Iteration\\limit} & \shortstack{Median completed\\iterations} & \shortstack{Reached limit\\$n/N$} \\
\midrule
\multicolumn{5}{l}{\emph{Table tennis ($N=25$ participants)}}\\
\addlinespace[1pt]
\texttt{jamica} (JAX-GPU) & likelihood-increment criterion (\texttt{min\_dll}, $10^{-9}$) & $3{,}000$ & $3{,}000$ & $25/25$ \\
\texttt{jamica} (JAX-CPU) & likelihood-increment criterion (\texttt{min\_dll}, $10^{-9}$) & $3{,}000$ & $3{,}000$ & $25/25$ \\
\texttt{jamica} (NumPy-CPU) & likelihood-increment criterion (\texttt{min\_dll}, $10^{-9}$) & $3{,}000$ & $3{,}000$ & $25/25$ \\
Picard & gradient tolerance ($10^{-6}$) & $5{,}000$ & $65$ & $0/25$ \\
Extended Infomax & weight change and small-angle criteria ($10^{-7}$) & $5{,}000$ & $80$ & $0/25$ \\
FastICA & unmixing convergence tolerance ($10^{-6}$) & $5{,}000$ & $197$ & $0/25$ \\
\midrule
\multicolumn{5}{l}{\emph{Eyes-closed rest ($N=29$ participants)}}\\
\addlinespace[1pt]
\texttt{jamica} (JAX-GPU) & likelihood-increment criterion (\texttt{min\_dll}, $10^{-9}$) & $3{,}000$ & $3{,}000$ & $29/29$ \\
Picard & gradient tolerance ($10^{-6}$) & $5{,}000$ & $43$ & $0/29$ \\
Extended Infomax & weight change and small-angle criteria ($10^{-7}$) & $5{,}000$ & $75$ & $0/29$ \\
FastICA & unmixing convergence tolerance ($10^{-6}$) & $5{,}000$ & $76$ & $0/29$ \\
\midrule
\multicolumn{5}{l}{\emph{Eyes-open rest ($N=42$ participants)}}\\
\addlinespace[1pt]
\texttt{jamica} (JAX-GPU) & likelihood-increment criterion (\texttt{min\_dll}, $10^{-9}$) & $3{,}000$ & $3{,}000$ & $42/42$ \\
Picard & gradient tolerance ($10^{-6}$) & $5{,}000$ & $85.5$ & $0/42$ \\
Extended Infomax & weight change and small-angle criteria ($10^{-7}$) & $5{,}000$ & $84$ & $0/42$ \\
FastICA & unmixing convergence tolerance ($10^{-6}$) & $5{,}000$ & $252$ & $1/42$ \\
\bottomrule
\end{tabular}
\end{table}

\begin{table}[htbp]
\centering
\caption{\textbf{Runtime, memory, and numerical agreement across AMICA implementations.}
One PCA-projected recording per dataset was fitted using eight CPU
cores (EPYC~9655) or one H100. Fit times are medians of three seeds at
1,000 iterations; per-iteration costs are slopes across four numbers
of iterations (Supplementary Table~\ref{tab:runtime-slopes}). GPU memory is
peak whole-device NVML memory (50-ms sampling). Agreement is relative
to the float64 full-batch \texttt{jamica} JAX-CPU fit, with unmixing rows
matched and sign-aligned. Rows are ordered by per-iteration cost.
Timing boundaries and block sizes differ between implementations.}
\label{tab:cross-implementation}
\footnotesize
\setlength{\tabcolsep}{3pt}
\renewcommand{\arraystretch}{0.88}
\begin{tabular}{lcccccc}
\toprule
Implementation & \shortstack{Fit time\\(s, 1000 it.)} & \shortstack{Per iteration\\(ms)} & \shortstack{Peak host\\RSS (GiB)} & \shortstack{Peak GPU memory,\\NVML (GiB)} & \shortstack{$|\Delta$ final LL$|$\\vs JAX-CPU} & \shortstack{Worst matched\\row $|r|$} \\
\midrule
\multicolumn{7}{l}{\textbf{Table tennis} (\texttt{sub-01}, $64\times785{,}328$) --- \emph{CPU, eight cores}}\\
\addlinespace[1pt]
\textbf{\texttt{jamica} (JAX, block-wise, mixed)} & $222.4$ & $221$ & $1.44$ & -- & $4.5{\times}10^{-7}$ & $1.0000$ \\
Fortran AMICA~1.7 & $513.6$ & $513$ & $0.92$ & -- & $1.1{\times}10^{-5}$ & $0.9993$ \\
\textbf{\texttt{jamica} (JAX, block-wise, float64)} & $866.9$ & $864$ & $1.44$ & -- & $2.1{\times}10^{-7}$ & $1.0000$ \\
\textbf{\texttt{jamica} (NumPy, mixed)} & $1436.1$ & $1445$ & $1.27$ & -- & $6.3{\times}10^{-9}$ & $1.0000$ \\
\textbf{\texttt{jamica} (JAX, full-batch, float64)} & $1993.3$ & $1991$ & $14.66$ & -- & $0$ & $1.0000$ \\
\textbf{\texttt{jamica} (NumPy, float64)} & $2326.0$ & $2344$ & $1.27$ & -- & $8.7{\times}10^{-8}$ & $1.0000$ \\
\texttt{pAMICA} (PyTorch) & $3027.8$ & $2984$ & $1.70$ & -- & $5.8{\times}10^{-5}$ & $0.9704$ \\
AMICA-Python (PyTorch) & $2996.2$ & $3029$ & $5.54$ & -- & $1.3{\times}10^{-4}$ & $0.9913$ \\
\texttt{pyamica} (PyTorch) & $3519.2$ & $3493$ & $2.44$ & -- & $1.2{\times}10^{-4}$ & $0.9874$ \\
\addlinespace[3pt]
\multicolumn{7}{l}{\textbf{Table tennis} (\texttt{sub-01}, $64\times785{,}328$) --- \emph{GPU, one H100}}\\
\addlinespace[1pt]
\textbf{\texttt{jamica} (JAX, block-wise, mixed)} & $8.4$ & $2$ & $2.14$ & $3.37$ & $1.6{\times}10^{-6}$ & $1.0000$ \\
\textbf{\texttt{jamica} (JAX, block-wise, float64)} & $9.8$ & $6$ & $2.07$ & $5.37$ & $2.1{\times}10^{-7}$ & $1.0000$ \\
AMICA-Python (PyTorch) & $50.7$ & $50$ & $2.12$ & $7.23$ & $1.3{\times}10^{-4}$ & $0.9851$ \\
\texttt{pyamica} (PyTorch) & $67.6$ & $67$ & $1.68$ & $21.32$ & $1.2{\times}10^{-4}$ & $0.9873$ \\
\texttt{pAMICA} (PyTorch) & $148.8$ & $148$ & $1.67$ & $1.81$ & $5.8{\times}10^{-5}$ & $0.9704$ \\
\midrule
\multicolumn{7}{l}{\textbf{Eyes-closed rest} (\texttt{sub-37}, $15\times194{,}275$) --- \emph{CPU, eight cores}}\\
\addlinespace[1pt]
\textbf{\texttt{jamica} (JAX, block-wise, mixed)} & $13.3$ & $13$ & $0.52$ & -- & $5.3{\times}10^{-5}$ & $0.9999$ \\
\textbf{\texttt{jamica} (JAX, block-wise, float64)} & $31.2$ & $31$ & $0.52$ & -- & $1.9{\times}10^{-7}$ & $1.0000$ \\
Fortran AMICA~1.7 & $35.9$ & $35$ & $0.29$ & -- & $1.9{\times}10^{-6}$ & $1.0000$ \\
\textbf{\texttt{jamica} (NumPy, mixed)} & $76.1$ & $77$ & $0.21$ & -- & $2.4{\times}10^{-7}$ & $1.0000$ \\
\textbf{\texttt{jamica} (JAX, full-batch, float64)} & $109.5$ & $109$ & $1.59$ & -- & $0$ & $1.0000$ \\
\texttt{pAMICA} (PyTorch) & $122.8$ & $124$ & $0.67$ & -- & $2.3{\times}10^{-4}$ & $0.9986$ \\
\textbf{\texttt{jamica} (NumPy, float64)} & $124.1$ & $125$ & $0.21$ & -- & $1.7{\times}10^{-7}$ & $1.0000$ \\
AMICA-Python (PyTorch) & $167.1$ & $169$ & $1.07$ & -- & $1.4{\times}10^{-4}$ & $0.9987$ \\
\texttt{pyamica} (PyTorch) & $217.8$ & $218$ & $1.55$ & -- & $2.2{\times}10^{-4}$ & $0.9983$ \\
\addlinespace[3pt]
\multicolumn{7}{l}{\textbf{Eyes-closed rest} (\texttt{sub-37}, $15\times194{,}275$) --- \emph{GPU, one H100}}\\
\addlinespace[1pt]
\textbf{\texttt{jamica} (JAX, block-wise, float64)} & $5.3$ & $2$ & $0.99$ & $1.62$ & $2.2{\times}10^{-7}$ & $1.0000$ \\
\textbf{\texttt{jamica} (JAX, block-wise, mixed)} & $4.0$ & ---$^{\dagger}$ & $1.09$ & $1.50$ & $4.5{\times}10^{-5}$ & $0.9999$ \\
\texttt{pyamica} (PyTorch) & $6.2$ & $6$ & $1.30$ & $2.47$ & $2.2{\times}10^{-4}$ & $0.9983$ \\
AMICA-Python (PyTorch) & $8.1$ & $8$ & $1.38$ & $1.81$ & $1.5{\times}10^{-4}$ & $0.9983$ \\
\texttt{pAMICA} (PyTorch) & $42.1$ & $42$ & $1.26$ & $1.33$ & $2.3{\times}10^{-4}$ & $0.9986$ \\
\midrule
\multicolumn{7}{l}{\textbf{Eyes-open rest} (\texttt{sub-01}, $64\times183{,}175$) --- \emph{CPU, eight cores}}\\
\addlinespace[1pt]
\textbf{\texttt{jamica} (JAX, block-wise, mixed)} & $52.7$ & $52$ & $0.68$ & -- & $4.6{\times}10^{-6}$ & $0.9998$ \\
Fortran AMICA~1.7 & $118.9$ & $118$ & $0.61$ & -- & $2.0{\times}10^{-5}$ & $0.9638$ \\
\textbf{\texttt{jamica} (JAX, block-wise, float64)} & $202.8$ & $202$ & $0.79$ & -- & $1.2{\times}10^{-6}$ & $1.0000$ \\
\textbf{\texttt{jamica} (NumPy, mixed)} & $321.1$ & $322$ & $0.41$ & -- & $6.6{\times}10^{-7}$ & $1.0000$ \\
\textbf{\texttt{jamica} (JAX, full-batch, float64)} & $438.5$ & $438$ & $3.90$ & -- & $0$ & $1.0000$ \\
\textbf{\texttt{jamica} (NumPy, float64)} & $531.0$ & $533$ & $0.41$ & -- & $7.3{\times}10^{-7}$ & $1.0000$ \\
AMICA-Python (PyTorch) & $680.7$ & $689$ & $2.49$ & -- & $3.5{\times}10^{-5}$ & $0.9469$ \\
\texttt{pAMICA} (PyTorch) & $696.5$ & $715$ & $1.09$ & -- & $4.1{\times}10^{-5}$ & $0.9674$ \\
\texttt{pyamica} (PyTorch) & $871.7$ & $875$ & $1.83$ & -- & $2.1{\times}10^{-5}$ & $0.9528$ \\
\addlinespace[3pt]
\multicolumn{7}{l}{\textbf{Eyes-open rest} (\texttt{sub-01}, $64\times183{,}175$) --- \emph{GPU, one H100}}\\
\addlinespace[1pt]
\textbf{\texttt{jamica} (JAX, block-wise, float64)} & $6.2$ & $2$ & $1.24$ & $2.37$ & $1.0{\times}10^{-6}$ & $1.0000$ \\
\textbf{\texttt{jamica} (JAX, block-wise, mixed)} & $8.4$ & $3$ & $1.42$ & $1.87$ & $3.1{\times}10^{-6}$ & $0.9999$ \\
AMICA-Python (PyTorch) & $16.2$ & $16$ & $1.54$ & $3.57$ & $4.3{\times}10^{-5}$ & $0.9519$ \\
\texttt{pyamica} (PyTorch) & $19.0$ & $19$ & $1.41$ & $5.97$ & $2.3{\times}10^{-5}$ & $0.9491$ \\
\texttt{pAMICA} (PyTorch) & $37.8$ & $36$ & $1.37$ & $1.53$ & $3.9{\times}10^{-5}$ & $0.9674$ \\
\bottomrule
\end{tabular}

\vspace{2pt}
{\footnotesize $^{\dagger}$ Not given: the fitted slope was negative (variation in first-use compilation exceeded the runtime increment).}
\end{table}

\begin{table}[htbp]
\centering
\caption{\textbf{Per-iteration cost and fixed timing overhead.}
Least-squares slopes (ms/iteration) and intercepts (s) of median fit
time against 100, 400, 700 and 1,000 completed iterations (three seeds
per number of iterations; Supplementary Table~\ref{tab:cross-implementation}).
Intercepts include compilation where timed. Negative coefficients
reflect regression estimates, not negative computational costs.}
\label{tab:runtime-slopes}
\small
\setlength{\tabcolsep}{3pt}
\begin{tabular}{lcccccc}
\toprule
 & \multicolumn{2}{c}{\shortstack{Table tennis\\\texttt{sub-01}}} & \multicolumn{2}{c}{\shortstack{Eyes-closed rest\\\texttt{sub-37}}} & \multicolumn{2}{c}{\shortstack{Eyes-open rest\\\texttt{sub-01}}} \\
\cmidrule(lr){2-3}\cmidrule(lr){4-5}\cmidrule(lr){6-7}
Implementation & Slope (ms) & Intercept (s) & Slope (ms) & Intercept (s) & Slope (ms) & Intercept (s) \\
\midrule
\multicolumn{7}{l}{\emph{CPU, eight cores}}\\
\addlinespace[1pt]
\texttt{jamica} (JAX, full-batch, float64) & $1991$ & $0.42$ & $109$ & $0.63$ & $438$ & $0.87$ \\
\texttt{jamica} (JAX, block-wise, float64) & $864$ & $0.08$ & $30.5$ & $0.72$ & $202$ & $0.99$ \\
\texttt{jamica} (JAX, block-wise, mixed) & $221$ & $-1.20$ & $12.5$ & $0.84$ & $51.8$ & $0.94$ \\
\texttt{jamica} (NumPy, float64) & $2344$ & $-20.21$ & $125$ & $-0.64$ & $533$ & $-2.46$ \\
\texttt{jamica} (NumPy, mixed) & $1445$ & $-8.22$ & $76.6$ & $-0.85$ & $322$ & $-1.19$ \\
Fortran AMICA~1.7 & $513$ & $0.44$ & $35.2$ & $0.91$ & $118$ & $0.57$ \\
AMICA-Python (PyTorch) & $3029$ & $-26.05$ & $169$ & $-1.33$ & $689$ & $-8.96$ \\
\texttt{pAMICA} (PyTorch) & $2984$ & $70.80$ & $124$ & $-2.93$ & $715$ & $3.79$ \\
\texttt{pyamica} (PyTorch) & $3493$ & $36.41$ & $218$ & $-1.02$ & $875$ & $-12.94$ \\
\midrule
\multicolumn{7}{l}{\emph{GPU, one H100}}\\
\addlinespace[1pt]
\texttt{jamica} (JAX, block-wise, float64) & $5.69$ & $4.15$ & $1.62$ & $3.53$ & $1.55$ & $5.23$ \\
\texttt{jamica} (JAX, block-wise, mixed) & $2.16$ & $6.21$ & $-0.18$ & $4.47$ & $2.55$ & $5.36$ \\
AMICA-Python (PyTorch) & $50.4$ & $0.34$ & $7.61$ & $0.39$ & $15.6$ & $0.74$ \\
\texttt{pAMICA} (PyTorch) & $148$ & $0.59$ & $41.8$ & $-0.32$ & $36.2$ & $1.53$ \\
\texttt{pyamica} (PyTorch) & $67.2$ & $0.40$ & $5.71$ & $0.50$ & $18.6$ & $0.24$ \\
\bottomrule
\end{tabular}
\end{table}

\begin{table}[htbp]
\centering
\caption{\textbf{Likelihood gain and effective model count across cohorts.}
Values are medians; real and surrogate cohorts use 16 retained PCs
and up to 2,000 iterations. The stationary control comprises ten seeds.}
\label{tab:multimodel-summary}

\footnotesize
\setlength{\tabcolsep}{3.5pt}
\renewcommand{\arraystretch}{1.08}

\begin{tabular}{
    >{\raggedright\arraybackslash}p{4.0cm}
    c
    ccc
    c
    >{\raggedright\arraybackslash}p{3.0cm}
}
\toprule
Cohort / reference &
\(n\) &
\(\Delta LL(2)\) &
\(\Delta LL(5)\) &
\(\Delta LL(10)\) &
\(N_{\mathrm{eff}}(10)\) &
Missing or flagged fits \\
\midrule

Table tennis, 120 channels
& 25
& 0.03496
& 0.05415
& 0.05995
& 8.767
& None \\

Table tennis, 19 channels
& 25
& 0.02744
& 0.04356
& 0.04825
& 8.538
& None \\

Eyes-closed rest, 19 channels
& 29
& 0.01948
& 0.03180
& 0.03653
& 7.774
& None \\

Eyes-open rest, 123 channels
& 42
& 0.03604
& 0.05195
& 0.05854
& 7.925
& None \\

\midrule

Table tennis phase surrogate
& 5
& 0.000019
& 0.000081
& 0.000183
& 9.978
& None \\

Eyes-closed rest phase surrogate
& 5
& 0.000781
& 0.002691
& 0.005541
& 9.475
& None \\

Synthetic stationary control
& 10 seeds
& 0.000444
& 0.002083
& 0.004672
& 1.933
& None \\

\bottomrule
\end{tabular}

\vspace{3pt}
\begin{minipage}{\linewidth}
\footnotesize
\textit{Notes.}
$\Delta LL(M)$ is the in-sample likelihood gain relative to $M=1$
(nats per retained component per sample). $N_{\mathrm{eff}}$ is the
perplexity of the model weights, $\exp(-\sum_m \pi_m\log\pi_m)$.
One surrogate was generated per participant. Effective model count
is not a specific index of stationarity.
\end{minipage}
\end{table}

\begin{table}[htbp]
\centering
\caption{\textbf{Multi-model recovery across ten simulations.}
Likelihood gains ($\Delta LL$) are relative to $M=1$; recovery metrics
and effective model counts refer to $M=3$. SIR: signal-to-interference
ratio; ARI: adjusted Rand index. The final column gives the gain at
$M=3$ in the matched stationary control.}
\label{tab:multimodel-seeds}
\small
\setlength{\tabcolsep}{3.5pt}
\begin{tabular}{cccccccccc}
\toprule
Seed & $\Delta LL(3)$ & $\Delta LL(10)$ & \shortstack{SIR\\(dB)} & \shortstack{Matched\\map error} & \shortstack{Accuracy\\(\%)} & ARI & \shortstack{Boundary\\F1} & $N_{\mathrm{eff}}$ & \shortstack{$\Delta LL(3)$\\stationary} \\
\midrule
0 & $0.3158$ & $0.3198$ & $34.18$ & $2.03{\times}10^{-4}$ & $99.944$ & $0.9983$ & $0.0455$ & $3.00$ & $0.00110$ \\
1 & $0.3091$ & $0.3044$ & $33.31$ & $2.76{\times}10^{-4}$ & $99.952$ & $0.9986$ & $0.0526$ & $3.00$ & $0.00072$ \\
2 & $0.3446$ & $0.3294$ & $34.19$ & $2.36{\times}10^{-4}$ & $99.995$ & $0.9998$ & $0.3333$ & $3.00$ & $0.00093$ \\
3 & $0.3435$ & $0.3152$ & $33.46$ & $2.35{\times}10^{-4}$ & $99.940$ & $0.9982$ & $0.0426$ & $3.00$ & $0.00104$ \\
4 & $0.2908$ & $0.2942$ & $34.30$ & $2.27{\times}10^{-4}$ & $99.935$ & $0.9980$ & $0.0392$ & $3.00$ & $0.00104$ \\
5 & $0.3064$ & $0.2901$ & $33.85$ & $2.58{\times}10^{-4}$ & $99.985$ & $0.9996$ & $0.1538$ & $3.00$ & $0.00094$ \\
6 & $0.2831$ & $0.2858$ & $33.83$ & $2.22{\times}10^{-4}$ & $99.820$ & $0.9946$ & $0.0146$ & $3.00$ & $0.00083$ \\
7 & $0.3135$ & $0.3121$ & $33.56$ & $2.26{\times}10^{-4}$ & $99.941$ & $0.9982$ & $0.0435$ & $3.00$ & $0.00075$ \\
8 & $0.3149$ & $0.3188$ & $34.11$ & $2.11{\times}10^{-4}$ & $99.951$ & $0.9985$ & $0.0513$ & $3.00$ & $0.00102$ \\
9 & $0.3127$ & $0.3160$ & $33.71$ & $2.26{\times}10^{-4}$ & $99.940$ & $0.9982$ & $0.0426$ & $3.00$ & $0.00094$ \\
\midrule
Median & $0.3131$ & $0.3136$ & $33.84$ & $2.27{\times}10^{-4}$ & $99.943$ & $0.9983$ & $0.0445$ & $3.00$ & $0.00094$ \\
\bottomrule
\end{tabular}

\vspace{2pt}
{\footnotesize All ten \(M=3\) fits matched the three generating regimes one-to-one, with no model weight below the collapse threshold.}
\end{table}

\begin{table}[htbp]
\centering
\caption{\textbf{Numerical agreement and MNE-Python interoperability.}
Results apply to the tested cases and configurations.}
\label{tab:parity}

\footnotesize
\setlength{\tabcolsep}{3pt}
\renewcommand{\arraystretch}{1.08}

\begin{tabular}{
    >{\raggedright\arraybackslash}p{2.05cm}
    >{\raggedright\arraybackslash}p{3.7cm}
    >{\raggedright\arraybackslash}p{3.15cm}
    >{\raggedright\arraybackslash}p{3.4cm}
    >{\raggedright\arraybackslash}p{2.8cm}
}
\toprule
Comparison & Data and configuration & Metric & Result & Scope \\
\midrule

\multirow{6}{=}{Fortran AMICA~1.7 agreement}
& 6-channel synthetic, \(K=1\), Newton, fixed initialization
& Relative \(\Delta LL\); \(r_W^{\min}\)
& \(1.31\times10^{-6}\%\); \(>1-10^{-12}\)
& 12,000 samples; 200 iterations \\

& 6-channel synthetic, \(K=3\), Newton, fixed initialization
& Relative \(\Delta LL\); \(r_W^{\min}\)
& \(2.85\times10^{-5}\%\); \(0.99999994\)
& 12,000 samples; 2,000 iterations \\

& 6-channel synthetic, \(K=3\), natural gradient, fixed initialization
& Relative \(\Delta LL\); \(r_W^{\min}\)
& \(1.53\times10^{-7}\%\); \(>1-10^{-12}\)
& 12,000 samples; 200 iterations \\

& 6-channel, \(K=3\), density parameters
& Matched \(r\); nRMSE/IQR for \(\alpha,\mu,\beta,\rho\)
& \(r\geq0.99999199\);
\(4.7\times10^{-4}\)--\(7.5\times10^{-3}\)
& 18 aligned density terms \\

& 6-channel synthetic, \(K=3\), Newton, free initialization in both implementations
& Relative \(\Delta LL\); \(r_W^{\min}\)
& Median \(1.56\times10^{-4}\%\) (range \(6.3\times10^{-5}\)--\(1.3\times10^{-3}\%\)); median \(0.9999953\) (minimum \(0.99907\))
& 5 seeds; 500 iterations \\

& Table tennis sub-01, 64 PCs, 30,000 samples, 100 iterations
& Absolute \(\Delta LL\) (relative);
\(\bar r_W\) (\(r_W^{\min}\))
& \(7.0\times10^{-7}\)
(\(7.9\times10^{-5}\%\));
\(0.99999994\) (\(0.99999948\))
& One participant; single model \\

\midrule

Cross-backend agreement
& Table tennis, 25 participants; JAX-GPU, JAX-CPU, NumPy-CPU
& Median \(r_W^{\min}\) (lowest);
\(\lvert\Delta\mathrm{MIR}\rvert_{\max}\)
& \(0.99999886\)--\(0.99999943\) (\(0.99621\));
\(0.1036\)~kbits/s
& Benchmark-level consistency \\

\midrule

Full-batch/block-wise agreement
& MNE sample; 30 PCs; 166,800 samples; 100 iterations; \texttt{float64}; \(B=1{,}024\)
& Absolute final \(\Delta LL\);
\(\lVert\Delta W\rVert_F/\lVert W\rVert_F\)
& \(5.90\times10^{-7}\);
\(1.32\times10^{-4}\)
& Separate test case \\

\midrule

MNE-Python interoperability
& \texttt{Raw}/\texttt{Epochs}, sources, exclusion, reconstruction,
reordering, rank reduction, model access, and ICLabel
& Direct tests (83 of 83 passed); continuous integration on Python~3.10--3.13 and three operating systems
& All tested workflows passed; median reconstruction residual of the 25 Table tennis JAX-GPU fits
\(2.7\times10^{-15}\)
& Not a universal conformance claim \\

\bottomrule
\end{tabular}

\vspace{3pt}
\begin{minipage}{\linewidth}
\footnotesize
\textit{Notes.}
\(\Delta LL\) denotes either a relative percentage or an absolute difference
in normalized log-likelihood, as indicated. The normalized objective is
expressed in nats per retained component per sample.
\(r_W^{\min}\) is the lowest Hungarian-matched, sign-aligned correlation
between unmixing rows within a fit. nRMSE/IQR is the root-mean-square difference
divided by the interquartile range of the reference values. Reference agreement was evaluated for single-model AMICA (\(M=1\)).
\end{minipage}
\end{table}

\begin{table}[htbp]
\centering
\caption{\textbf{Memory savings and numerical agreement with block-wise fitting.}
Paired float64 JAX-CPU fits on six Table tennis recordings used identical
inputs, 64 components, seed~0, 60 iterations and eight requested threads.
Block-wise fits used 4,096 samples. RSS: resident set size;
$r_W^{\min}$: lowest matched, sign-aligned unmixing-row correlation;
$|\Delta LL|$: absolute normalized log-likelihood difference.
Relative Frobenius differences use the full-batch matrix as reference.}
\label{tab:memory-pair-agreement}
\small
\setlength{\tabcolsep}{4pt}
\begin{tabular}{lccccccc}
\toprule
Recording & Samples & \shortstack{Full-batch\\RSS (GiB)} & \shortstack{Block-wise\\RSS (GiB)} & \shortstack{Reduction\\(\%)} & $r_W^{\min}$ & $|\Delta LL|$ & $\lVert\Delta W\rVert_F/\lVert W\rVert_F$ \\
\midrule
\texttt{sub-01} & $785{,}328$ & $14.66$ & $1.44$ & $90.2$ & $0.9999998$ & $3.98{\times}10^{-6}$ & $1.78{\times}10^{-4}$ \\
\texttt{sub-02} & $1{,}364{,}633$ & $24.92$ & $2.28$ & $90.9$ & $0.99339$ & $5.33{\times}10^{-3}$ & $5.44{\times}10^{-2}$ \\
\texttt{sub-03} & $1{,}099{,}796$ & $20.24$ & $1.89$ & $90.6$ & $0.9999997$ & $2.64{\times}10^{-5}$ & $2.67{\times}10^{-4}$ \\
\texttt{sub-04} & $1{,}057{,}036$ & $19.46$ & $1.84$ & $90.6$ & $0.9999998$ & $1.23{\times}10^{-6}$ & $1.98{\times}10^{-4}$ \\
\texttt{sub-05} & $1{,}038{,}926$ & $18.97$ & $1.81$ & $90.5$ & $0.9999998$ & $8.55{\times}10^{-7}$ & $1.95{\times}10^{-4}$ \\
\texttt{sub-06} & $1{,}042{,}909$ & $19.05$ & $1.82$ & $90.5$ & $0.9999993$ & $7.16{\times}10^{-6}$ & $2.69{\times}10^{-4}$ \\
\midrule
Median & -- & $19.26$ & $1.83$ & $90.5$ & $0.9999997$ & $5.57{\times}10^{-6}$ & $2.32{\times}10^{-4}$ \\
\bottomrule
\end{tabular}
\end{table}

\begin{table}[htbp]
\centering
\caption{\textbf{Recovery of simulated sources under noise and artifacts.}
Values are medians (IQR) across 20 realizations per condition. Column
headings give \texttt{jamica} iteration limits; comparators used their
default iteration limits. The Amari index is zero for perfect separation up to
permutation and scaling~\citep{Amari1996}. Clean values are shown at
higher precision.}
\label{tab:synthetic-recovery}
\small
\setlength{\tabcolsep}{2.5pt}
\begin{tabular}{lccccc}
\toprule
Condition & \shortstack{\texttt{jamica}\\3,000} & \shortstack{\texttt{jamica}\\10,000} & Picard & \shortstack{Extended\\Infomax} & FastICA \\
\midrule
\multicolumn{6}{l}{\emph{Matched topography $|r|$ (higher is better)}}\\
Clean & \shortstack{$0.999961$\\($0.000007$)} & \shortstack{$0.999961$\\($0.000006$)} & \shortstack{$0.999915$\\($0.000021$)} & \shortstack{$0.999914$\\($0.000023$)} & \shortstack{$0.999900$\\($0.000026$)} \\
Noise & $0.976$ ($0.009$) & $0.977$ ($0.009$) & $0.983$ ($0.010$) & $0.980$ ($0.017$) & $0.986$ ($0.005$) \\
Noise + EOG & $0.971$ ($0.016$) & $0.974$ ($0.011$) & $0.981$ ($0.013$) & $0.980$ ($0.014$) & $0.986$ ($0.005$) \\
Noise + ECG & $0.972$ ($0.011$) & $0.972$ ($0.011$) & $0.980$ ($0.010$) & $0.977$ ($0.035$) & $0.985$ ($0.005$) \\
Noise + EOG + ECG & $0.973$ ($0.016$) & $0.973$ ($0.012$) & $0.979$ ($0.011$) & $0.977$ ($0.014$) & $0.985$ ($0.006$) \\
\midrule
\multicolumn{6}{l}{\emph{Matched-source time-course $|r|$ (higher is better)}}\\
Clean & \shortstack{$0.999969$\\($0.000003$)} & \shortstack{$0.999969$\\($0.000003$)} & \shortstack{$0.999881$\\($0.000030$)} & \shortstack{$0.999881$\\($0.000032$)} & \shortstack{$0.999861$\\($0.000018$)} \\
Noise & $0.656$ ($0.096$) & $0.656$ ($0.095$) & $0.656$ ($0.082$) & $0.669$ ($0.061$) & $0.670$ ($0.064$) \\
Noise + EOG & $0.629$ ($0.107$) & $0.638$ ($0.099$) & $0.652$ ($0.081$) & $0.657$ ($0.074$) & $0.664$ ($0.056$) \\
Noise + ECG & $0.652$ ($0.104$) & $0.652$ ($0.093$) & $0.654$ ($0.061$) & $0.646$ ($0.145$) & $0.668$ ($0.061$) \\
Noise + EOG + ECG & $0.628$ ($0.109$) & $0.636$ ($0.107$) & $0.652$ ($0.084$) & $0.653$ ($0.086$) & $0.661$ ($0.084$) \\
\midrule
\multicolumn{6}{l}{\emph{Amari index (lower is better)}}\\
Clean & \shortstack{$0.00133$\\($0.00005$)} & \shortstack{$0.00133$\\($0.00004$)} & \shortstack{$0.00215$\\($0.00011$)} & \shortstack{$0.00216$\\($0.00011$)} & \shortstack{$0.00235$\\($0.00014$)} \\
Noise & $0.085$ ($0.014$) & $0.085$ ($0.015$) & $0.083$ ($0.015$) & $0.088$ ($0.016$) & $0.082$ ($0.012$) \\
Noise + EOG & $0.089$ ($0.013$) & $0.087$ ($0.016$) & $0.082$ ($0.012$) & $0.096$ ($0.019$) & $0.083$ ($0.011$) \\
Noise + ECG & $0.093$ ($0.015$) & $0.093$ ($0.013$) & $0.091$ ($0.014$) & $0.097$ ($0.022$) & $0.085$ ($0.014$) \\
Noise + EOG + ECG & $0.094$ ($0.016$) & $0.094$ ($0.016$) & $0.090$ ($0.011$) & $0.102$ ($0.020$) & $0.088$ ($0.011$) \\
\bottomrule
\end{tabular}
\end{table}

\begin{table}[htbp]
\centering
\caption{\textbf{Mixed precision versus float64 on GPU.}
Paired differences are mixed minus float64 (MIR in kbits/s; remnant PMI [PMI] and
near-dipolar fractions [ND] in percentage points). Fit-time ratios are
float64 divided by mixed. Matched $|r|$ values summarize absolute
correlations between Hungarian-matched sensor-space unmixing rows:
the cohort median of within-recording medians, and the cohort median
and minimum of within-recording minima. The last column counts
recordings with any matched $|r|<0.9$. Fits used the same solver commit,
seed and 3,000-iteration limit.}
\label{tab:mixed-precision}
\footnotesize
\setlength{\tabcolsep}{2.25pt}
\begin{tabular}{lcccccccccc}
\toprule
Dataset & $N$ & \shortstack{$\Delta$MIR\\median} & \shortstack{$|\Delta$MIR$|$\\max.} & \shortstack{$\Delta$PMI\\median} & \shortstack{$\Delta$ND 5\%\\median} & \shortstack{$\Delta$ND 10\%\\median} & \shortstack{Fit-time\\ratio\\median} & \shortstack{Matched\\$|r|$ median} & \shortstack{Lowest matched\\$|r|$\\median (min.)} & \shortstack{Lowest\\$|r|<0.9$\\$n/N$} \\
\midrule
Table tennis & $25$ & $+0.0014$ & $0.040$ & $-0.0042$ & $+0.00$ & $+0.00$ & $1.40$ & $0.999999$ & $0.9994$ ($0.896$) & $1/25$ \\
Eyes-closed rest & $29$ & $+0.0001$ & $0.078$ & $+0.0008$ & $+0.00$ & $+0.00$ & $1.23$ & $0.999976$ & $0.9977$ ($0.578$) & $4/29$ \\
Eyes-open rest & $42$ & $-0.0010$ & $0.309$ & $+0.0013$ & $+0.00$ & $+0.00$ & $1.07$ & $0.999968$ & $0.9842$ ($0.478$) & $12/42$ \\
\bottomrule
\end{tabular}
\end{table}

\begin{table}[htbp]
\centering
\caption{\textbf{Stopping reasons for mixed-precision GPU fits.}
Counts indicate termination at the learning-rate floor (likelihood
decrease with learning rate at or below \texttt{minlrate}), likelihood-increment criterion
(\texttt{min\_dll}), or iteration limit. All 96 corresponding float64
fits reached 3,000 iterations (Supplementary Table~\ref{tab:stopping-status}).}
\label{tab:mixed-stopping}
\small
\setlength{\tabcolsep}{5pt}
\begin{tabular}{lcccccc}
\toprule
Dataset & $N$ & \shortstack{Learning-rate\\floor} & \shortstack{Likelihood\\criterion} & \shortstack{Iteration\\limit} & \shortstack{Median completed\\iterations} & Range \\
\midrule
Table tennis & $25$ & $18$ & $3$ & $4$ & $2{,}556$ & $1{,}564$--$3{,}000$ \\
Eyes-closed rest & $29$ & $24$ & $3$ & $2$ & $1{,}493$ & $849$--$3{,}000$ \\
Eyes-open rest & $42$ & $27$ & $7$ & $8$ & $2{,}365.5$ & $1{,}627$--$3{,}000$ \\
\midrule
All & $96$ & $69$ & $13$ & $14$ & -- & -- \\
\bottomrule
\end{tabular}
\end{table}

\begin{table}[htbp]
\centering
\caption{\textbf{CPU runtime and memory for NumPy and JAX backends.}
Table tennis fits used 64 threads (EPYC~9655), 64 components and
250 iterations. NumPy used automatic blocking; JAX used the smallest
and fastest blocks tested on all 25 recordings. Runtime medians include
selected reruns; IQRs describe first runs.}
\label{tab:numpy-cpu}
\small
\setlength{\tabcolsep}{4pt}
\begin{tabular}{llcccc}
\toprule
Backend and precision & Block size & $N$ & \shortstack{Median\\(s per iteration\\per $10^6$ samples)} & \shortstack{First-run IQR\\(s per iteration\\per $10^6$ samples)} & \shortstack{Peak RSS\\(GiB)} \\
\midrule
\texttt{jamica} NumPy (CPU, float64) & auto (512) & $25$ & $3.337$ & $[3.311,\, 3.366]$ & $1.74$ \\
\texttt{jamica} NumPy (CPU, mixed) & auto (512) & $25$ & $1.947$ & $[1.932,\, 1.957]$ & $1.75$ \\
\midrule
\texttt{jamica} JAX (CPU, float64) & 1{,}024 & $25$ & $1.257$ & $[1.251,\, 1.276]$ & $1.91$ \\
\texttt{jamica} JAX (CPU, float64) & fastest (524{,}288) & $25$ & $0.856$ & $[0.846,\, 0.864]$ & $22.61$ \\
\texttt{jamica} JAX (CPU, mixed) & 1{,}024 & $25$ & $0.783$ & $[0.774,\, 0.789]$ & $1.90$ \\
\texttt{jamica} JAX (CPU, mixed) & fastest (524{,}288) & $25$ & $0.451$ & $[0.445,\, 0.457]$ & $13.28$ \\
\bottomrule
\end{tabular}
\end{table}

\begin{table}[htbp]
\centering
\caption{\textbf{Effect of concurrent fits on timing.}
Medians of $n$ fits run alone or on shared nodes, with the shared-to-alone
ratio (above 1 indicates slowdown). Timing refers to steady per-iteration
time where available and whole-fit time otherwise. Layout names match
the benchmark archive.}
\label{tab:node-sharing}
\small
\setlength{\tabcolsep}{4pt}
\begin{tabular}{lllcccc}
\toprule
Layout & Implementation & Timed & $n$ & Alone (s) & Shared (s) & Ratio \\
\midrule
\multicolumn{7}{l}{\emph{CPU nodes (fir, AMD EPYC~9655)}}\\
\addlinespace[1pt]
\texttt{socket\_isolated\_2x64c\_n3} & \texttt{jamica} (JAX) & per iteration & $3$ & $0.834$ & $0.828$ & $0.993$ \\
 & \texttt{jamica} (NumPy) & per iteration & $3$ & $2.384$ & $2.429$ & $1.019$ \\
 & \texttt{pAMICA} (PyTorch) & whole fit & $3$ & $111.499$ & $137.496$ & $1.233$ \\
 & \texttt{pyamica} (PyTorch) & per iteration & $3$ & $1.167$ & $1.216$ & $1.042$ \\
 & AMICA-Python (PyTorch) & whole fit & $3$ & $60.611$ & $60.955$ & $1.006$ \\
\addlinespace[2pt]
\texttt{socket\_isolated\_2x64c\_n6} & \texttt{pAMICA} (PyTorch) & whole fit & $6$ & $130.751$ & $128.327$ & $0.981$ \\
 & \texttt{pyamica} (PyTorch) & per iteration & $6$ & $1.173$ & $1.202$ & $1.025$ \\
\addlinespace[2pt]
\texttt{condC\_64c\_validation} & \texttt{jamica} (JAX) & per iteration & $6$ & $0.804$ & $0.809$ & $1.005$ \\
 & \texttt{jamica} (NumPy) & per iteration & $6$ & $2.405$ & $2.444$ & $1.016$ \\
 & \texttt{pAMICA} (PyTorch) & whole fit & $6$ & $85.937$ & $77.896$ & $0.906$ \\
 & \texttt{pyamica} (PyTorch) & per iteration & $6$ & $0.850$ & $0.870$ & $1.023$ \\
 & AMICA-Python (PyTorch) & whole fit & $6$ & $59.524$ & $59.926$ & $1.007$ \\
\midrule
\multicolumn{7}{l}{\emph{GPU nodes (TamIA, four H100 per node)}}\\
\addlinespace[1pt]
\texttt{4xH100\_gpu\_packed} & \texttt{jamica} (JAX) & per iteration & $3$ & $0.0055$ & $0.0055$ & $0.993$ \\
 & \texttt{pAMICA} (PyTorch) & whole fit & $3$ & $13.015$ & $13.115$ & $1.008$ \\
 & \texttt{pyamica} (PyTorch) & per iteration & $3$ & $0.065$ & $0.066$ & $1.001$ \\
 & AMICA-Python (PyTorch) & whole fit & $3$ & $5.341$ & $5.331$ & $0.998$ \\
\addlinespace[2pt]
\texttt{4xH100\_gpu\_stage3} & \texttt{jamica} (JAX) & per iteration & $3$ & $0.0055$ & $0.0055$ & $1.000$ \\
\bottomrule
\end{tabular}
\end{table}

\clearpage
\section*{Supplementary Methods}
\label{sec:supp-methods}

\subsection*{Reference, backend, and block-wise comparisons}

The reference was Fortran AMICA~1.7~\citep{Palmer2011_techreport,SCCN_AMICA}, compiled with the MKL code path using GCC~12.3, FlexiBLAS~\citep{FlexiBLAS}, and \texttt{-cpp -DMKL -O3 -march=native -fopenmp}.
The three vector-math routines \texttt{vdLn}, \texttt{vdExp}, and \texttt{vdAbs} were supplied using standard elementary functions.
The MKL branch implements the documented score exponent $\rho-1$, rather than the fallback branch's $\rho-0$.
Four source changes replaced the rejected scalar \texttt{random\_seed(PUT=...)} call by its argument-free form, initialized the otherwise unset component-index array in the fixed-initialization branch, and guarded two reduction blocks by the conditions controlling their arrays.
The fixed-initialization synthetic test case mixed six sources of different distributions into six channels (12,000 samples); iteration limits were 200 ($K=1$, Newton), 2,000 ($K=3$, Newton), and 200 ($K=3$, natural gradient).
Free-initialization $K=3$ comparisons used five seeds and 500 iterations.
The real-EEG check used 30,000 samples of Table tennis sub-01, 64 PCs and 100 iterations.
Density-term assignment was performed within matched components before comparison.
Relative likelihood differences are reported as percentages, with absolute likelihood differences in normalized units.

Cross-backend comparisons used matched inputs, seeds, configurations, and iteration limits for JAX-GPU, JAX-CPU, and NumPy-CPU~\citep{JAX2018,Harris2020}.
A separate test case on the MNE-Python sample recording (30 components, 166,800 observations, 100 iterations, block size 1,024) tested block-wise numerical agreement.
The six Table tennis pairs instead used the recorded full-batch and automatic-block configurations, identical input hashes, seed 0, eight requested threads and 60 completed iterations.
Automatic blocking resolved to 4,096 samples.
Unmixing matrices were aligned by maximizing absolute row correlations using Hungarian assignment~\citep{Kuhn1955}, with signs aligned by the matched correlations.
Relative Frobenius differences use the full-batch matrix as denominator without additional row scaling.
Five of the six pairs agreed closely and one (sub-02) did not (Supplementary Table~\ref{tab:memory-pair-agreement}); the separate MNE-Python test case does not substitute for these pairs.

\subsection*{Real-EEG preprocessing and metric estimation}

The analysis retained 120 scalp EEG channels for Table tennis, excluding noise-reference, electromyographic and inertial channels, all 19 channels for Eyes-closed rest, and 123 of the 127 stored channels for Eyes-open rest (those with a position in MNE's \texttt{standard\_1005} montage).
Recordings were resampled to 250~Hz, filtered with MNE's finite impulse response (FIR) filter (\texttt{firwin} design, 1--100~Hz), and notch filtered at 60~Hz for Table tennis or 50~Hz for rest.
The reference was retained as loaded.
The 19-channel Table tennis multi-model subset matched 10--20 channel names (including T3--T6 aliases), requiring at least 16 matches.
The single-model retained dimensions were 64, 15 and 64, respectively.
The primary comparison used float64 JAX-GPU fits and the same per-recording preprocessing for each comparator.
Mixed-precision fits were evaluated separately.

Complete MIR~\citep{Delorme2012,Frank2022} used a square unmixing matrix in the retained PCA space.
Source activations were scaled to unit variance and the corresponding unmixing rows were rescaled by the same factors.
At most 20,000 observations were subsampled with seed 42.
Marginal entropy used 100 equal-width bins over each signal's observed range, with no clipping and the Miller--Madow first-order correction:
\begin{equation*}
\widehat h(Z)=-\sum_{b:p_b>0}p_b\log_2p_b+\log_2\Delta+\frac{K_{\mathrm{occ}}-1}{2N\ln 2},
\end{equation*}
where $p_b$ is empirical bin probability, $\Delta$ is bin width, $K_{\mathrm{occ}}$ is the number of occupied bins, and $N$ is the subsample size.
The determinant correction in complete MIR uses the correspondingly rescaled unmixing matrix.
Remnant PMI~\citep{Frank2022} used row-standardized signals, the same seed-42 sampling policy, 32 equal-frequency (quantile) bins per signal, and no clipping.
The mutual information bias correction is the sum of the two marginal entropy corrections minus the joint entropy correction.
Input PMI used all analyzed scalp channels, not the first $D$ channels or PCA coordinates.

The dipolarity calculation uses the four-shell spherical head model~\citep{Frank2022} (shell radii in the ratios 71:72:79:85, with the sphere center and outer radius fitted to each recording's electrode positions; conductivities 0.33, 1.0, 0.0042, and 0.33~S/m for brain, cerebrospinal fluid, skull, and scalp), identity covariance, available electrode coordinates and average-reference projection for dipole fitting.
Near-dipolar fractions use all retained components as denominator, so a failed dipole fit counts as not near-dipolar; no dipole fit failed in any of the 555 decompositions evaluated.
Near-dipolar fractions of all three cohorts were recomputed in one pass from the saved decompositions with MNE-Python~1.12.1, after removing auxiliary digitization points with undefined coordinates.

\subsection*{Synthetic EEG generation and source-recovery metrics}
\label{sec:supp-synthetic-eeg}

Two complementary 20-seed simulations were analyzed.
The clean controlled comparison used identical externally centered and PCA-whitened arrays and a shared QR-derived initial unmixing matrix (seed 42); the broader simulation used MNE-Python interfaces (\texttt{mne.preprocessing.ICA} for the comparators and \texttt{jamica.fit\_ica} for \texttt{jamica}).
Both use 32 cortical sources, 59 sensor channels, 300,000 samples (1,200~s at 250~Hz), per-seed source locations, heterogeneous source marginals and spectrally colored carriers.
Source families include Laplace, Student-$t$, uniform, skewed exponential, sinusoidal and autoregressive signals.
The clean controlled comparison evaluates one seed-level median per method; the maps shown in Figure~\ref{fig:reference-agreement} are the three sources of seed 101 whose highest correlation across the five fits was lowest.
A fixed-orientation forward projection from the MNE sample dataset~\citep{Gramfort2013,Gramfort2014}, average referencing, and 1-Hz high-pass filtering define the sensor and truth coordinates.
The broader benchmark included clean, noise, noise plus EOG, noise plus ECG, and combined contamination conditions, retaining 32 components for clean/noise and 36 in artifact-containing conditions.
Sensor noise was calibrated in average-referenced coordinates; EOG was simulated with MNE and ECG using a far-field EEG spatial gradient and a QRS/T waveform.
The final measured postprocessing median SNRs were 11.47, 10.59, 10.76, and 10.00~dB for the four contaminated conditions, respectively.
All 20 seeds per method and condition were present at the reported iteration limits.

Let $\mathbf a_i$ and $\widehat{\mathbf a}_j$ be true and estimated sensor maps in the same reference.
We maximized $\sum_i |\mathrm{corr}(\mathbf a_i,\widehat{\mathbf a}_{\sigma(i)})|$ over injective assignments $\sigma$ using the Hungarian algorithm~\citep{Kuhn1955}.
The same assignment identifies the estimated source time course for comparison with each true source.
The absolute Pearson correlations of maps and time courses were summarized by the median across sources, then by the median and interquartile range across independent recordings.
Extra estimated components in artifact-containing conditions were not assigned to true neural sources.
For the square matched gain matrix $G=\widehat W_{\mathrm{matched}} A_{\mathrm{true}}$ in sensor coordinates, the Amari index~\citep{Amari1996} is
\begin{equation*}
\frac{1}{2D(D-1)}\left[\sum_i\left(\frac{\sum_j|G_{ij}|}{\max_j|G_{ij}|}-1\right)+\sum_j\left(\frac{\sum_i|G_{ij}|}{\max_i|G_{ij}|}-1\right)\right].
\end{equation*}
It measures departure from a scaled permutation matrix.
The planted-source MIR rows are omitted because they do not measure ground-truth recovery directly.

\subsection*{Computational benchmarking protocol}
\label{sec:supp-computational-benchmark}

The fit-time experiment (five recordings) ran each CPU fit on four cores (\texttt{AMICA\_THREADS=4}), pinned to one of the eight NUMA domains of an exclusive 192-core AMD EPYC~9655 node, with eight fits running concurrently (Slurm job 8662421); each GPU fit used one H100.
The CPU fits of the real-EEG benchmark were packed at 48 fits per node and were excluded from timing.
The experiment on other AMICA implementations (a 100-iteration comparison on Table tennis sub-01 and the three-recording curves) used eight-core CPU slots and one H100.
Three-recording curves included 100, 400, 700 and 1,000 iterations; the study manifest specifies three seeds.
The reported slope and intercept summaries use these four numbers of iterations; a negative fitted intercept is a regression estimate, not a physical negative overhead.
The Python fit-call and Fortran executable timing boundaries differ.
Fortran timing includes initialization and output writing but not input serialization.
Reported normalized likelihoods are not an externally recomputed common objective.

The CPU sweep used 64 threads per socket-isolated slot; GPU sweeps used one H100.
The per-iteration rate is the steady-state time per iteration where a package records one (\texttt{jamica} and \texttt{pyamica}), which excludes start-up and compilation, and fit time divided by completed iterations otherwise.
Fortran AMICA ran single-threaded in the CPU sweep and is therefore not shown with the 64-thread fits; it is compared at eight threads in the experiment on other AMICA implementations.
Block sizes were 1,024, 4,096, 16,384, 65,536, 262,144, 524,288 and 1,048,576, plus full batch where supported.
The largest finite block contains 20 eligible recordings; other plotted standard finite blocks use 25.
The NumPy automatic setting at 64 retained components resolved to 512.
The CPU pyamica full-batch cell was rerun at true full batch (block equal to the recording length) for all 25 recordings.
The study manifest reports 17 CPU reruns, 13 selected second runs and four selections of the faster run.
The curves use selected cohort medians and original first-run quartiles; these are not the quartiles of the selected distribution.
Shared-node sensitivity was evaluated separately for the two-fits-per-node CPU layout of the sweeps and the four-fits-per-node GPU layout (Supplementary Table~\ref{tab:node-sharing}); checks of the other layouts are not in the archived export.

Host memory was measured as process RSS; NVML peaks in the GPU sweeps and in the experiment on other AMICA implementations were sampled every 50~ms and are distinct from framework allocator counters.
Per-iteration times are normalized per million observations.
The number-of-iterations experiment uses 65,536-sample blocks, with 50--500 iterations on CPU and 100--3,000 on GPU.
Runs with a fixed number of iterations disabled early stopping, whereas the fits with early stopping enabled (Table~\ref{tab:q3-experiments}) use estimator-specific stopping rules.
The mixed-precision cohort analysis uses paired recording IDs and reports median within-recording speed ratios, not ratios of marginal medians.
Component agreement across precision settings was computed for all 96 pairs as the absolute correlation between Hungarian-matched unmixing rows in sensor space (Supplementary Table~\ref{tab:mixed-precision}).
Whole-device NVML peaks are not available for the 96-recording fits.

\subsection*{Multi-model evaluation and statistical reporting}

The ten synthetic data seeds are 0--9 and fit seeds 1000--1009.
Each of three regimes contains 25,000 samples of 16 linearly mixed Laplacian sources, with the stationary control using one mixing matrix throughout.
Hungarian assignment of fitted models to generating regimes maximizes total posterior mass with one-to-one matching.
Maximum-posterior sample labels are compared with true regime labels after assignment; adjusted Rand index (ARI) evaluates partition agreement.
Boundary F1 uses one-to-one matches within one second of each true transition.
Unsmoothed posterior-label fluctuations can create many extra transitions and lower F1 despite high sample accuracy.
The empirical fits use 16 PCs and orders 1--10; the full four cohort series and two five-recording surrogate cohorts contain finite likelihood values for every order in the aggregate.
Model-prior diagnostics beyond effective model counts require the raw model records.
Likelihood gains are in-sample and do not establish model order.
All real-EEG tests use the participant as the unit of analysis.
The primary nine MIR contrasts and each secondary outcome family (nine contrasts each) use separate Holm adjustments.
Bootstrap intervals are pointwise, using 10,000 paired resamples, seed 42.

\subsection*{Implementation details and defaults}
\label{sec:supp-implementation-defaults}

\subsubsection*{Optimization schedule}

Natural-gradient updates~\citep{Amari1996} are used
before iteration \texttt{newt\_start} (default~50),
after which the pairwise asymptotic-Newton
refinement~\citep{Palmer2008_icassp} is enabled,
subject to the positive-definiteness conditions
described in Section~\ref{sec:amica-model}.
The effective learning rate is gradually increased
toward the applicable learning-rate ceiling,
with a default Newton ramp parameter of 10.

The initial matrix and shape-parameter learning
rates are 0.01 and 0.05, respectively.
Likelihood decreases trigger learning-rate
reductions, with default multiplicative factors
of 0.5 for both rates.
Repeated decreases additionally reduce the
learning-rate ceiling according to the configured
decrease counter (\texttt{max\_decs}, default~3).
Benchmark-specific learning rates and stopping
overrides are described in the computational
benchmarking protocol.

\subsubsection*{Numerical safeguards}

Likelihoods and posterior responsibilities are
evaluated in log space using log-sum-exp or
equivalent stabilized softmax calculations.
Small positive floors are applied to probability
weights, effective sample counts, and denominators
where required to avoid numerical singularities.

Source-density mixture weights are floored at
\(10^{-10}\) before renormalization, while model
prior probabilities are floored at \(10^{-30}\).
The inverse-scale parameters are constrained to
the interval \([10^{-8},100]\) and the shape
parameters to \([1,2]\) under the default
configuration.

Small absolute standardized residuals are
protected by dtype-appropriate positive floors
during power and logarithm evaluations.
Additional denominator safeguards are applied
during density-parameter and Newton updates.

Candidate matrix updates are checked for
finiteness, and invalid updates are rejected
in favor of the preceding parameter state.
The inverse mixing matrix is evaluated using
a direct matrix inverse where numerically valid,
with a pseudoinverse fallback when required.

Column normalization and the corresponding
density-parameter transformations are described
in Section~\ref{sec:amica-model}.

\subsubsection*{Convergence and stopping criteria}

For convergence monitoring, the log-likelihood
in Equation~\ref{eq:amica-likelihood} is normalized
by the number of retained components and effective
observations.
When preprocessing includes a sphering transform,
its log-determinant contribution is included in
the implemented likelihood.

Let \(\ell_n\) denote the normalized log-likelihood
at iteration \(n\).
The signed likelihood increment is
\begin{equation}
\Delta\ell_n=\ell_n-\ell_{n-1}.
\end{equation}

The matrix-update norm is calculated as the
root-mean-square magnitude of the update direction,
\begin{equation}
\delta_n
=
\sqrt{
\frac{1}{MD^2}
\sum_{m=1}^{M}
\left\|
\mathbf{A}^{(m)}\mathbf{H}^{(m)}
\right\|_F^2
}.
\label{eq:supp-update-norm}
\end{equation}

With the default convergence settings, fitting
terminates when any of the following conditions
is satisfied:
\begin{enumerate}
    \item The signed likelihood increment remains
    below \texttt{min\_dll} (\(10^{-9}\)) for more
    than \texttt{max\_incs} consecutive iterations
    (default~10).

    \item The matrix-update norm falls below or
    equals \texttt{min\_grad\_norm} (\(10^{-7}\)),
    when gradient-norm stopping is enabled.

    \item A likelihood decrease occurs while the
    learning rate is at or below \texttt{minlrate}
    (\(10^{-8}\)), or while the matrix-update norm
    satisfies the gradient threshold.

    \item The iteration limit is reached.
\end{enumerate}

The likelihood-increment and gradient-norm
criteria are enabled by default.
For fixed-iteration computational comparisons,
the benchmark runner disables these stopping
families using
\texttt{use\_min\_dll=False},
\texttt{use\_grad\_norm=False},
\texttt{minlrate=0}, and
\texttt{min\_grad\_norm=0}.
Completed iteration counts are checked against
the requested numbers of iterations.

\subsubsection*{Mixed-precision computation}

The default numerical precision is float64.
The optional mixed-precision mode
(\texttt{dtype="mixed"}) stores the sphered
observations and evaluates block-level source
projections and generalized-Gaussian E-step
operations in float32.

On GPUs, the JAX backend dispatches eligible E-steps to a custom
Pallas/Triton kernel, with the standard XLA implementation as fallback.
In the benchmarked commit, the automatic path requires a supported GPU,
an available Triton backend, \(1\leq K\leq8\), and at least 256
samples per block; CPU execution never uses the kernel. Matrix products
request full float32 precision rather than reduced-precision TF32
arithmetic.

Block-level sufficient statistics are promoted
to float64 before accumulation across blocks.
Likelihood accumulation, parameter updates,
Newton corrections, and convergence monitoring
are performed in float64.

For single-model fits, the log-determinant
contributions of the unmixing and sphering
matrices are incorporated in float64.
For multi-model fits, the model-specific
unmixing log-determinants enter the float32
per-observation posterior calculations,
whereas the sphering contribution is
accumulated in float64.

Mixed precision reduces the computational and
memory requirements of the E-step but does not
eliminate rounding errors introduced during
float32 operations.
Near convergence, fluctuations in the estimated
likelihood can interact with the learning-rate
schedule and stopping criteria.
Termination at the learning-rate floor is
therefore distinguished from termination under
the likelihood-increment criterion.

The computational and decomposition-level
effects of mixed precision are evaluated
separately from the primary float64 benchmarks,
as described in the computational benchmarking
protocol.

\subsubsection*{Likelihood-based sample rejection}

Likelihood-based sample rejection is disabled
by default and in all reported benchmarks.
When enabled, samples are rejected when their
per-observation log-likelihood falls below
\begin{equation}
\tau
=
\overline{\ell}_{\mathrm{good}}
-
r_{\mathrm{rej}}\,
\sigma_{\ell,\mathrm{good}},
\label{eq:supp-rejection-threshold}
\end{equation}
where the mean and population standard deviation
are evaluated over the currently retained samples,
and \(r_{\mathrm{rej}}\) is the configured
\texttt{rejsig} threshold (default~3).

Rejection is evaluated at scheduled iterations,
beginning at \texttt{rejstart} (default~2),
with interval \texttt{rejint} (default~3)
and at most \texttt{numrej} rejection rounds
(default~5).

Rejected observations are excluded from subsequent
parameter-estimation statistics through a
zero-weight mask and are not subsequently
re-admitted.
For multi-model fits, a single global mask is
constructed from the marginal observation
log-likelihood, rather than using separate
rejection masks for each model.

\subsubsection*{Multi-model parameter estimation}

Multi-model fits maintain separate parameter sets
\begin{equation}
\Theta^{(m)}
=
\left\{
\mathbf{W}^{(m)},
\mathbf{A}^{(m)},
\mathbf{c}^{(m)},
\pi_m,
\boldsymbol{\alpha}^{(m)},
\boldsymbol{\mu}^{(m)},
\boldsymbol{\beta}^{(m)},
\boldsymbol{\rho}^{(m)}
\right\}.
\end{equation}

All models operate within one shared sphered
coordinate system.
Density and matrix updates are weighted by the
corresponding model responsibilities
(Equation~\ref{eq:amica-posterior}).

By default, model centers are updated for
multi-model fits, while center estimation for
single-model fits follows the centering
configuration.
Component sharing across models and model-specific
sphering transforms are not implemented.

\subsection*{Reproducibility}

The December 7 archive contains study descriptions, aggregated results, selected per-fit records, figure/table exports and a SHA-256 manifest.
Solver commit \texttt{0820572}, harness commits \texttt{8fc06ad} and \texttt{5bb00f3}, and export commit \texttt{5a2987b} identify the principal campaign and aggregation versions.
Exact provenance is retained per study and artifact.
Commit \texttt{0820572} reports version 0.3.0 but is 23 commits after the v0.3.0 release tag (\texttt{1d1b227a41}); its \texttt{jamica} package is byte-identical to the released version 0.4.0.
See the availability statement.

\FloatBarrier

\end{document}